\documentclass[
 reprint,
superscriptaddress,
 amsmath,amssymb,
 aps,
pra,
nofootinbib,longbibliography]{revtex4-1}
\usepackage{hyperref}
\usepackage{graphicx}
\usepackage{dcolumn}
\usepackage{bm}
\usepackage{verbatim}
\usepackage{float}
\usepackage{balance}
\usepackage{natbib}
\usepackage{color}
\usepackage{graphicx}
\usepackage{amsmath}
\usepackage{lipsum} 

\usepackage{hyperref}

\usepackage{graphicx}
\usepackage{dcolumn}
\usepackage{bm}
\usepackage{verbatim}
\usepackage{float}
\usepackage{natbib}
\usepackage{cases}

\begin{document}
\title{Photon-mediated interactions and cavity-modified Lamb shifts\\ in the multimode Tavis–Cummings model  }

\author{Abdullah Al Rafi Mahmud}
\affiliation{Department of Mathematics, Villanova University, Villanova, Pennsylvania 19085, USA}

\author{Vasil~Rokaj}
 \email{vasil.rokaj@villanova.edu}
\affiliation{Department of Physics, Villanova University, 
             Villanova, Pennsylvania 19085, USA}

\begin{abstract}
We develop a unified Schrieffer-Wolff framework for
photon-mediated interactions in the single- and multimode
Tavis-Cummings models. For a single photon mode, we derive
an analytically solvable effective Hamiltonian describing
all-to-all interactions between emitters and establish its
regime of validity through comparison with the exact
Tavis-Cummings spectrum. While the effective analytical theory
accurately captures the low-energy physics away from
resonance, it breaks down near resonance, where
polaritonic light-matter hybridization becomes essential.
Extending the theory to a continuum of photon modes,
we identify a logarithmic singularity in the effective
interaction as the photonic cutoff approaches the emitter
resonance. The logarithmic singularity occurs in all considered dimensions and its prefactor encodes information about the dimensionality of the electromagnetic continuum. This is also true for the ultraviolet, high-energy behavior of the photon-mediated interactions. Finally, applying our multimode theory to a cavity, we predict a a cavity-induced suppression of the Lamb shift
relative to its free-space value, with a magnitude
governed by the emitter properties and cavity mirror
separation, providing a potentially measurable signature
of cavity-induced radiative renormalization.
\end{abstract}

\maketitle

\section{Introduction}

Quantum electrodynamics (QED) provides the fundamental framework for describing the interaction between light and matter at the quantum level and stands among the most successful theories of modern physics~\cite{greiner1996,Weinberg,cohen1997photons}. At its core, QED reveals that electromagnetic fields and matter are intrinsically coupled, continuously exchanging energy and momentum through electromagnetic interactions. Advances in quantum optics, atomic physics, and materials science have enabled unprecedented control over these interactions by confining electromagnetic fields inside optical, microwave and terahertz cavities~\cite{harochekleppner, GarciaVidal2021, Ruggenthaler2018, Ebbesen2016}. The resulting enhancement of light-matter coupling has given rise to cavity QED~\cite{HarocheNobel,harochekleppner}, whose influence now extends across a broad range of disciplines, including polaritonic chemistry~\cite{Hutchison2012,Ebbesen2016,Jino2016,Sidler2022,JoelReview,GarciaVidal2021}, cavity quantum materials~\cite{SchlawinSentefReview,ITeReview,BaydinCavityReview}, and quantum information science and technology~\cite{shore1993,WallrafTC,WallrafDressed,WeiXiongReview}.

In confined electromagnetic environments, including cavities~\cite{harochekleppner}, waveguides~\cite{WaveguideQEDReview}, split-ring resonators~\cite{FaistCavityHall}, and optomechanical systems~\cite{AspelmeyerReview2014} these interactions can be tailored by engineering the vacuum electromagnetic field interacting with matter. Through the exchange of virtual photons, otherwise independent quantum emitters acquire effective interactions~\cite{ZuecoEffective, GeneralCavityInteractionsFeist, CavitymediatedElectrostatics, DagRokaj2024} that can provide a resource for quantum simulation and information processing~\cite{shore1993,WallrafTC,WallrafDressed, cavityerrordetection}, and generate collective quantum behavior for the control of quantum materials~\cite{Schlawin2022, ITeReview, BaydinCavityReview}, and chemical properties~\cite{VidalEbbesenReview, Ruggenthaler2018, WeiXiongReview}. 

In the dispersive regime, where light and matter are far detuned, these interactions are often described by effective theories in which the photonic degrees of freedom are integrated out, yielding an emitter-only description governed by photon-mediated interactions~\cite{ZuecoEffective, PhotonfreeQEDFT, CavitymediatedElectrostatics, DagRokaj2024, GeneralCavityInteractionsFeist}. Such approaches are widely employed throughout quantum optics and condensed-matter physics. Nevertheless, it is not completely understood what is the structure and the limitations of such effective descriptions as one approaches light-matter resonances or considers multimode photonic environments. At the same time the advent of of cavity quantum materials engineering~\cite{Schlawin2022, ITeReview, BaydinCavityReview} and polaritonic chemistry~\cite{VidalEbbesenReview, Ruggenthaler2018, WeiXiongReview, JoelReview} challenge the single-mode approximation in standard models and call for a deeper understanding of multimode effects on quantum matter in structured photonic environments. These include among other phenomena, multimode mass renormalization effects~\cite{nonperturbativemassrenormalization, surfacemediatedultrastrong2deg, Rokaj2022}, vacuum-induced energy shifts~\cite{Lambshift, NonperturbativeVacuumShifts, collectiveLambshift}, and macroscopic vacuum forces~\cite{Casimir:1948dh, ShegaiCasimirForce, buhmann2013dispersionI}.

\begin{figure*}[ht]
    \centering
    \includegraphics[width=0.9\linewidth]{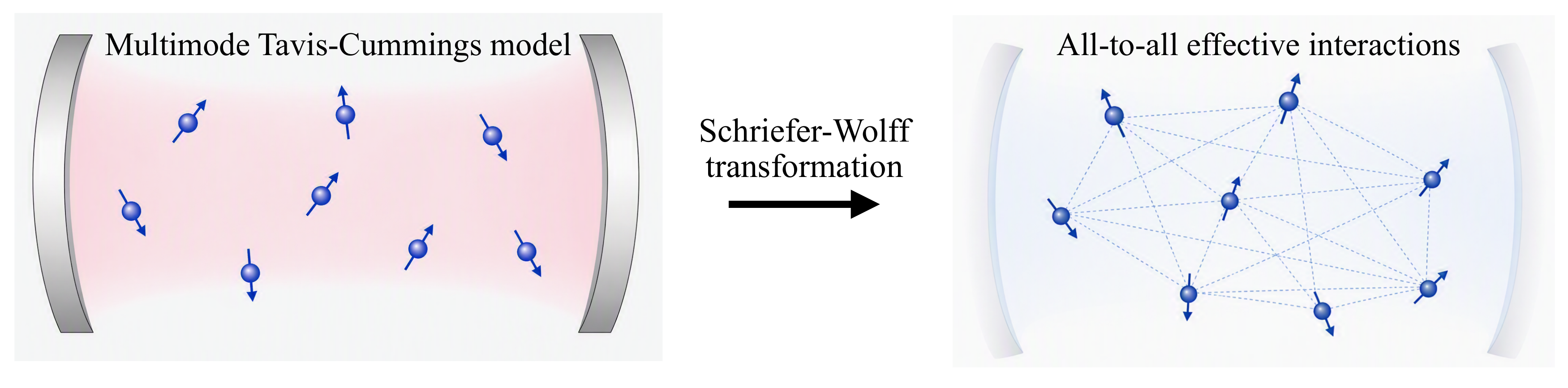}
    \caption{(Left) Illustration of the multimode Tavis-Cummings (mTC) model as an ensemble of two-level emitters (visualized as spins) coupled to the vacuum field of a multimode optical cavity. (Right) Via the Schriefer-Wolf (SW) transformation we eliminate the vacuum field from the mTC model. The SW tranaformation maps the mTC model to a system of two-level emitters with all-to-all effective interactions, which no longer includes photonic degrees of freedom. For each photon mode the resulting interaction strength scales quadratically with the light-matter coupling and inversely with the emitter-photon detuning. }
    \label{SWmodel}
\end{figure*}

In this work, we investigate the above questions by focusing on the Tavis-Cummings (TC) model~\cite{TavisCummings}, from the conventional single-mode setting to its multimode generalization. The TC model is paradigmatic for quantum optics and cavity QED~\cite{KnightBook2012}, and was originally introduced as an extension of the Jaynes-Cummings model to an ensemble of identical two-level emitters collectively coupled to a quantized electromagnetic mode~\cite{jaynes1963,shore1993}. Since then it has become a cornerstone of many-particle quantum optics. To this end, we derive analytically the Schrieffer-Wolff~\cite{SchriefferWolf} transformation that eliminates to second-order perturbation theory the light-matter coupling in the single-mode TC model, and yields an effective Hamiltonian describing all-to-all interactions between the emitters mediated by virtual photons (also illustrated in Fig.~\ref{SWmodel}). The resulting interactions scale quadratically with the light-matter coupling and inversely with the atom-photon detuning. Owing to its mathematical form, we provide the full analytical solution for the energy spectrum of the effective SW Hamiltonian, as well as the structure of its corresponding many-particle eigenstates for an arbitrary number of emitters $N$. To test our analytical solution and the validity of the SW effective Hamiltonian, we compare the energy spectrum and the correlations between the emitters coming from the SW theory with the exact numerical diagonalization for the full Tavis-Cummings model across the parameter space with up to $N=8$ emitters.

Our analysis shows that the effective SW model provides an accurate description throughout much of the dispersive regime but becomes increasingly inadequate as resonance is approached. While the effective theory reproduces the low-energy spectrum away from resonance, it develops singular interaction strengths as the emitter-photon detuning tends to zero, and no longer captures important spectral and correlation properties of the interacting light-matter system. We attribute this breakdown to the emergence of polaritonic hybrid states under resonant coupling~\cite{PolaritonPanorama, RokajHarmonic, KnightBook2012}, suggesting that the limitations of the emitter-only description are closely connected to light-matter hybridization near resonance. Consistent with this interpretation, the effective Hamiltonian fails to capture the pronounced coupling- and detuning-dependent correlation structure present in the exact TC model, which reflects the hybrid nature of the underlying excitations.

Having established the accuracy of the effective theory in the dispersive, off-resonant regime, we further extend the SW theory to the multimode Tavis-Cummings (mTC) model and derive the analytical structure of the resulting photon-mediated interactions for an arbitrary amount of photon modes in the long-wavelength approximation. By integrating in the continuum all photon modes up to a photon-momentum cutoff $\Lambda$, we obtain an effective multimode interaction whose strength contains both polynomial and logarithmic contributions as a function of $\Lambda$. As expected from quantum electrodynamics, the interaction grows with increasing cutoff and exhibits ultraviolet (UV) divergences as a function of $\Lambda$, manifesting the typical UV behavior of QED~\cite{Weinberg, BetheRenorm, greiner1996}. Further, we find that the UV contribution follows a power-law scaling with the cutoff, $\mathcal{V}_D\propto \Lambda^D$, whose power is equal to the dimensionality $D$ of the system. Most interestingly, the effective interaction also displays singular behavior at finite frequencies (low energies) when the cutoff reaches resonant emitter-photon coupling. Our analysis reveals that this low-energy, resonant singularity has a universal logarithmic form that appears independently of the dimensionality of the photonic environment, signaling the breakdown of the perturbative SW transformation in the vicinity of resonance. At the same time, the coefficient multiplying the logarithm encodes the dimensionality of the electromagnetic bath, providing a direct fingerprint of the underlying photonic continuum. These results establish a unified picture of multimode photon-mediated interactions, where universal resonant logarithmic singularities coexist with dimensionality-dependent ultraviolet divergences.

Based on our multimode SW theory we consider the mTC model in a cavity photonic environment and uncover the cavity-modification of the Lamb shift~\cite{Lambshift} in the two-level emitter. Our results reveal that the cavity environment suppresses the Lamb shift relative to free space, consistent with the reduced photonic density of states away from cavity resonances. The cavity-induced modification scales quadratically with the emitter dipole matrix element $d$ and inversely with its excitation frequency $\omega_a$, indicating that low-energy excitations are particularly susceptible to cavity-induced effects. Further, we highlight that despite the collective coupling of the $N$ emitters to the cavity, no collective effect is observed in the cavity modification of the Lamb shift~\cite{collectiveLambshift}. Importantly, the cavity modification exhibits a strong dependence on the cavity geometry, decaying quartically with the mirror separation $a$, as $1/a^4$. This dependence provides a potential experimental route to control and detect the cavity-induced Lamb shift through variations in the mirror separation.

\section{Single Mode Tavis-Cummings Model}

An ensemble of $N$ identical, non-interacting two-level emitters coupled to a single mode of an optical cavity under the dipole and rotating-wave approximations is described by the well-known Tavis-Cummings model\cite{TavisCummings, shore1993}. Setting $\hbar=1$, the Tavis-Cummings Hamiltonian reads
\begin{equation}
    H_{\rm TC}=\underbrace{\omega a^{\dagger} a + \frac{\omega_{a}}{2}\sum^N_i \sigma^z_i}_{H_0=H_{p}+H_s} +\underbrace{g\sum^N_{i}\left(\sigma^+_ia + \sigma^-_ia^{\dagger}\right)}_{H_{\rm int}}.
\end{equation}
In the above $\omega_a$ is the excitation frequency of the quantum emitters, and $\omega$ is the frequency of the quantized photonic mode. Further, $g=d\sqrt{\omega/2\epsilon_0 V}$ is the light-matter coupling strength which depends on the dipole transition matrix element $d$ of the two-level emitters and the effective mode volume $V$ of the quantized field~\cite{KnightBook2012}. Note that in $H_{\rm TC}$ for simplicity the zero-point energy of the photon mode $E_{\rm zpe}=\omega/2$ is omitted. 

It is important to also mention that in the Tavis-Cummings model the two-level systems are assumed to be in fixed positions with non-overlapping wavefunctions such that they can be treated effectivelly as distinguishable particles~\cite{TavisCummings}. The operators $a,a^{\dagger}$ are the photon annihilation and creation operators satisfying bosonic commutation relations $[a,a^{\dagger}]=1$, and $\sigma^z, \sigma^x, \sigma^y$ are the Pauli matrices describing the quantum emitters, with $\sigma^{\pm}=\frac{\sigma^x\pm \textrm{i}\sigma^y}{2}$, which satisfy the SU(2) spin algebra~\cite{KnightBook2012, shore1993, GriffithsQM},
\begin{equation}\label{spin algebra}
[\sigma^z_i,\sigma^{\pm}_j]=\pm 2\sigma^{\pm}_j\delta_{ij}, \;\; [\sigma^+_i,\sigma^-_j]=\sigma^z_i\delta_{ij}.
\end{equation}

Our goal is to derive the photon-mediated interactions between the emitters, via integrating out the photon mode. To do so, we will employ the Schriefer-Wolf (SW) transformation~\cite{SchriefferWolf} which is formulated as the unitary transformation
\begin{eqnarray}
    H_{\rm SW} = e^{S} H e^{-S},
\end{eqnarray}
where $S$ is the generator of the SW transformation. Here we will derive the effective SW Hamiltonian up to second-order in the light-matter coupling strength. However, in Appendix~\ref{GeneralSW} we provide a general formulation to all orders of $g$ and discuss higher-order corrections. The perturbative expansion of the SW transformation to second order in the coupling constant $g$ is
\begin{eqnarray}
    H_{\rm SW}= H_0+ H_{\rm int} +[S, H_0] + [S, H_{\rm int}] + \frac{1}{2}[S,[S,H_0]].
\end{eqnarray}
Following the SW method, we search for an operator $S$ that satisfies the condition $[S,H_0] = -H_{\text{int}}$~\cite{SchriefferWolf}. With this condition satisfied we obtain the following form for the SW Hamiltonian
\begin{eqnarray}
     H_{\rm SW} = H_0 + \frac{1}{2} [S,H_{\text{int}}] 
\end{eqnarray}

For $S$ we write the following ansatz
\begin{eqnarray}
    S=g \alpha \sum_j\left(a^{\dagger}\sigma^-_j -a \sigma^+_j\right),
\end{eqnarray}
where the parameter $\alpha$ needs to be found via demanding $[S,H_0]=-H_{\rm int}$. To compute the commutators of the $S$ operators with $H_0$ will use the bosonic algebra of the cavity-photon operators $[a^{\dagger},a^{\dagger}a]=-a^{\dagger} ,\;\; [a,a^{\dagger}a]=a$, and the spin algebra of the two-level system given in Eq.(\ref{spin algebra}). Next we compute the commutators of the non-interacting spins $H_s$ and photon Hamiltonians $H_p$  with $S$,
\begin{eqnarray}
  &&  [S,H_s]=g\alpha \omega_a\sum^N_{i=1} \left( a^{\dagger} \sigma^-_i +a \sigma^+_i\right)\\
&& [S,H_p]=-g\alpha \omega\sum^N_{i=1} \left( a^{\dagger} \sigma^-_i +a \sigma^+_i\right)
\end{eqnarray}
We add the above two expressions and we find the result for commutator of the total non-interacting Hamiltonian. 
\begin{equation}\label{Scommutator}
  [S,H_0]=[S,H_p +H_s]=g\alpha(\omega_a-\omega) \sum^N_{i=1} \left( a^{\dagger} \sigma^-_i +a \sigma^+_i\right)  \end{equation}
By demanding $[S,H_0]=-H_{\rm int}$ we find that $\alpha=-1/(\omega_a-\omega)$. Thus, the final expression for the SW transformation is
\begin{equation}\label{Sgenerator}
    S=-\frac{g}{\omega_a-\omega} \sum^N_{i=1}\left(a^{\dagger}\sigma^-_i -a \sigma^+_i\right).
\end{equation}
which depends on the detuning between the cavity and the atoms $\Delta=\omega_a-\omega$ and the light-matter coupling strength $g$. To derive the SW Hamiltonian to second order in light-matter coupling strength $g$ we compute the commutator,
\begin{eqnarray}
    [S,H_{\rm int}]=\frac{2g^2}{\omega_a-\omega}\sum_i \sigma^z_i a^{\dagger}a+\frac{2g^2}{\omega_a-\omega}\sum_{i,j}\sigma^{+}_i\sigma^-_j.
    \end{eqnarray}
   Given the above commutator we obtain the expression for the SW Hamiltonian
   \begin{eqnarray}\label{SW Hamiltonian}
       H_{\rm SW}&=&\omega a^{\dagger} a + \frac{\omega_{a}}{2}\sum_i \sigma^z_i +\frac{g^2}{\omega_a-\omega} \left(a^{\dagger}a+\frac{1}{2}\right)\sum_i \sigma^z_i\nonumber\\
       &+& \frac{g^2}{\omega_a-\omega}\sum_{i\neq j}\sigma^{+}_i\sigma^-_j +\frac{g^2N}{2(\omega_a-\omega)}\mathbb{I}.
   \end{eqnarray}
Note that in the last step to obtain the above result we also used that  $\sum_i\sigma^+_i\sigma^-_i=(N\mathbb{I}+\sum_i\sigma^z_i)/2$, where $\mathbb{I}$ is the identity. The number operator $a^{\dagger}a$ commutes with the $H_{\rm SW}$ and consequently we can project $H_{\rm SW}$ on a photon Fock state $|n\rangle$~\cite{GriffithsQM} and the Hamiltonian depends only parametrically on $n$.
\begin{eqnarray}\label{SWeffective}
H^{(n)}_{\rm SW}&=&\omega n+\left[\frac{\omega_{a}}{2} +\frac{ g^2}{\omega_a-\omega} \left(n+\frac{1}{2}\right) \right]\sum_i \sigma^z_i \nonumber\\
&+& \frac{g^2}{\omega_a-\omega}\sum_{i\neq j}\sigma^{+}_i\sigma^-_j +\frac{Ng^2}{2(\omega_a-\omega)}\mathbb{I}
\end{eqnarray}

\subsection{Properties of the Effective Hamiltonian and the Mediated Interactions}

The expression in Eq.~(\ref{SWeffective}) is one of the key findings of this work as it provides an effective Hamiltonian in which the photon operators have been integrated out and contains only matter degrees of freedom describing matter. This reduces significantly the complexity of the problem and as we will see later allows for an exact analytical solution. Further, it is important to highlight that due to the fact that $H_{\rm SW}$ commutes with $a^{\dagger}a$, the corresponding eigenstates of $H^{(n)}_{\rm SW}$ are of the form, $|\Psi\rangle=|\Phi^{(n)}_s\rangle\otimes|n\rangle\equiv|\Phi^{(n)}_s\rangle|n\rangle$ where $|\Phi^{(n)}_s\rangle$ is an eigenstate of  $H^{(n)}_{\rm SW}$ which contains only spin operators. Therefore, the SW solution disentangles matter and photons, and provides an eigenspace of solutions which is a tensor product between spin-states and photonic Fock states. Further, from the expression of the SW Hamiltonian in (\ref{SWeffective}) we deduce that the photons mediate all-to-all interactions 
\begin{equation}
   \mathcal{V}=\frac{g^2}{\omega_a-\omega}\sum_{i \neq j}\sigma^{+}_i\sigma^-_j 
\end{equation}
between the two-level emitters. These interactions arise even for zero physical photons in the system, as they are mediated by the exchange of virtual photons, or equivalently quantum vacuum fluctuations. This is the hallmark of a quantum field theory and has no analog in classical physics~\cite{SchweberQEDHistory, Weinberg, greiner1996}. It is important to note that sign of the interactions depends critically on the detuning $\Delta=\omega_a-\omega$ between the two-level system and the photons, and we observe that for a blue-detuned cavity $\Delta<0$ the interactions are attractive, while for a red-detuned cavity $\Delta>0$, the interactions are repulsive. 

At the same the cavity photons introduce also a single-particle term $(n+1/2)g^2 \sigma^z/(\omega_a-\omega)$ which modifies the single-particle energy spectrum. The single-particle energy contribution grows linearly with the photon number $n$. In vacuum, where $n=0$, and we have no photons in the system, the single-particle energy term contribution becomes $g^2/2(\omega_a-\omega)$. This implies that we have vacuum-induced renormalization of the energy spectrum of the two-level system.

At zero detuning $\Delta=\omega_a-\omega=0$ the SW transformation $S$ of Eq.(\ref{Sgenerator}) is not well-defined, and the photon-mediated interactions as well as the single-particle contribution diverge. This, breakdown of the SW transformation for a single mode is a consequence of the fact that in resonance, the emitters and the mode are not in  tensor product states as found via the SW transformation, but form an entangled hybrid states, known a dressed-states or polaritons~\cite{KnightBook2012}, which cannot be captured via the SW method. This can be understood explicitly in the single particle limit, $N=1$, in the context of the Jaynes-Cummings model~\cite{shore1993} where the dressed states for $\Delta=0$ describe an entangled state between the atom and the photons~\cite{shore1993, scully1997}. The SW transformation fails to capture this important property. This observation underscores the importance of resonant coupling in light-matter systems. Finally, it is important to mention that although a constant energy term $\sim Ng^2/2(\omega_a\omega)$ appears in Eq.(\ref{SWeffective}) the ground-state energy of the system is not modified by the light-matter interaction. This is true because in the ground-state of the SW Hamiltonian all two-level emitters are in their ground state and each emitter yields a negative energy contribution  $- g^2/2(\omega_a-\omega)$. Upon summing this over all emitters exactly cancels the positive constant energy term. Therefore the ground-state energy of the SW Hamiltonian is not modified, in agreement with the TC model and the rotating-wave approximation.

\section{Analytical Solution of the Effective Hamiltonian}\label{Analytic Spectrum}

The SW Hamiltonian can also be written in a more compact way as 
\begin{equation}
    H_{\rm SW}=\omega a^\dagger a + \left(\frac{\omega_{a}}{2}+ \frac{g^2a^\dagger a}{\omega_a-\omega} \right)\sum_i \sigma^z_i  + \frac{g^2}{\omega_a-\omega}\sum_{i,j}\sigma^+_i\sigma^-_j
\end{equation}
and by introducing the collective spin operators $S_z=\sum_i\sigma^z_i/2, S_{\pm}=\sum_i\sigma^{\pm}_i$ it simplifies further,
\begin{equation}
   H_{\rm SW}= \omega a^\dagger a + \omega_a S_z + \frac{2g^2}{\omega_a-\omega} a^\dagger a S_z + \frac{g^2}{\omega_a-\omega} S_+ S_-
\end{equation}

The quadrature of the total spin $\mathbf{S}=(S_x,S_y,S_z)$ operator is $\mathbf{S}^2 = S^2_x+S^2_y+S^2_z$ and in terms of the collective raising and lowering spin operators $S_{\pm}$ can be written as
\begin{equation}
    \mathbf{S}^2=S_+S_--S_z+S^2_z.
\end{equation}
Using the above result the SW Hamiltonian can be written entirely in terms of the quadrature of the total spin operator $\mathbf{S}^2$ and its $z$-component $S_z$,
\begin{equation}
    H_{\rm SW}= \omega a^\dagger a + \omega_a S_z + \frac{2g^2a^\dagger a}{\omega_a-\omega}  S_z + \frac{g^2}{\omega_a-\omega}\left(\mathbf{S}^2-S^2_z+S_z\right).
\end{equation}
The operator $\mathbf{S}^2$ commutes with $S_z$ and their eigenstates are $|J,M\rangle$ where $J$ is quantum number for the total spin and $M$ the quantum number for the projection on the $z$ component and render the eigenvalues $\mathbf{S}^2|J,M\rangle=J(J+1)|J,M\rangle$ and $S_z|J,M\rangle=M|J,M\rangle$  ~\cite{GriffithsQM}. At the same the number operator $a^{\dagger}a$ commutes with the $H_{\rm SW}$ and as a consequence we can write the complete set of eigenstates of $H_{\rm SW}$ in terms of the tensor product between the photonic Fock states $|n\rangle$ and the non-interacting spin-states $|J,M\rangle$ as $|n,J,M\rangle$. The eigenenergies of $H_{\rm SW}$ are then found to be,
\begin{eqnarray}\label{AnalyticEnergies}
    E_{nJM} &=& \omega n + \omega_a M + \frac{2g^2}{\omega_a - \omega} n M \\
    &+&\frac{g^2}{\omega_a - \omega} \Big[ J(J+1) - M(M-1) \Big] \nonumber
\end{eqnarray}
where $M = k - N/2$ (with $k$ being the number of excited atoms), and the total spin $J$ takes values in integer steps: $J \in \{N/2, N/2-1, \dots, |M|\}$~\cite{GriffithsQM}. Thus, we see that utilizing the SW method we are able to obtain the energy spectrum of the TC model analytically for an arbitrary number $N$ of two-level systems to second-order in perturbation theory. Due to the perturbative nature of the SW transformation the analytical solution is expected to be accurate for dimensionless light-matter coupling being $g<0.1$. To validate concretely the accuracy of our SW theory, in what follows we compare quantitatively the analytical SW solution for the energy spectrum to the exact numerical spectrum of the TC model for a fixed number of two-level systems.

\subsection{Comparison to Exact Numerical Spectrum of the Tavis-Cummings model}

\begin{figure*}[htbp]
    \centering
\includegraphics[width=\linewidth]{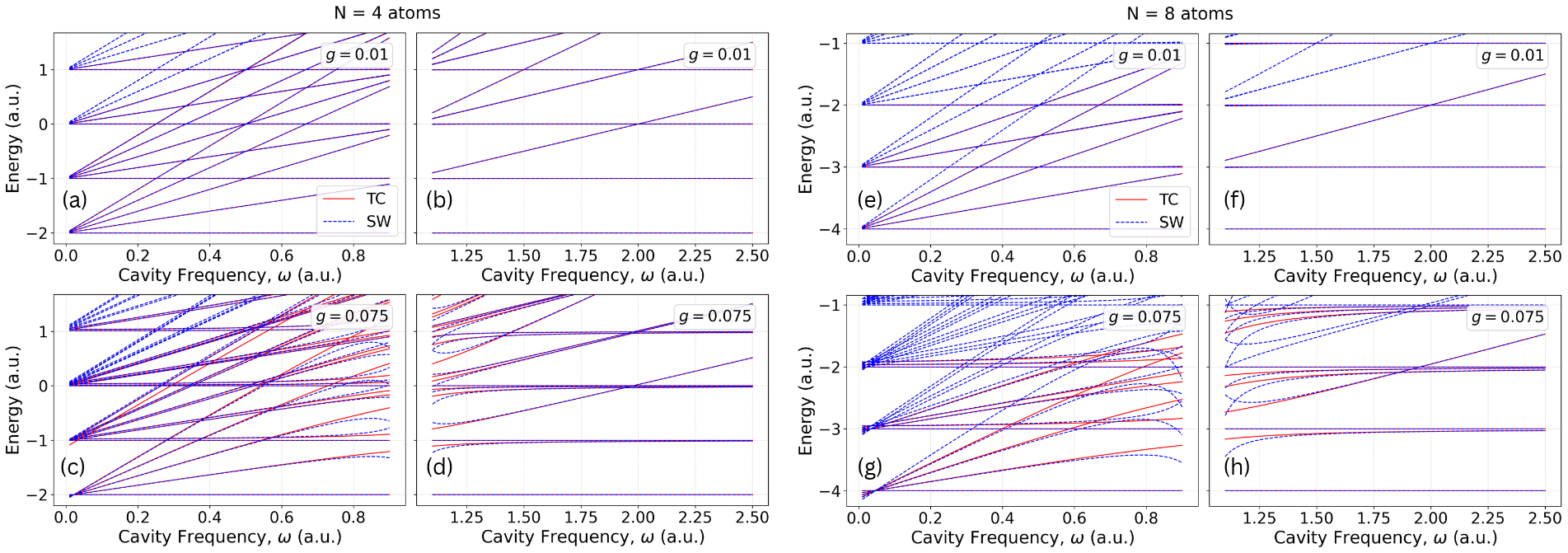}
    \caption{\small 
         Comparison of the numerically exact Tavis--Cummings (TC)
    energy spectrum and the analytical
    Schrieffer--Wolff (SW) energy spectrum
    as a function of the cavity frequency $\omega$ for
    $N=4$ (a--d) and $N=8$ (e--h) emitters. The light--matter coupling strengths are $g=0.01$ (top row) and $g=0.075$ (bottom row).
    The atomic transition frequency is set to $\omega_a=1$.
    The vicinity of resonance is excluded due to the
    singularity of the SW Hamiltonian at $\omega=\omega_a$. More energy states from SW Hamiltonian are plotted to capture all lower-energy lines of the TC model.
    }
    \label{fig:TCSWenergy}
\end{figure*}

\begin{figure*}[htbp]
    \centering
\includegraphics[width=\linewidth]{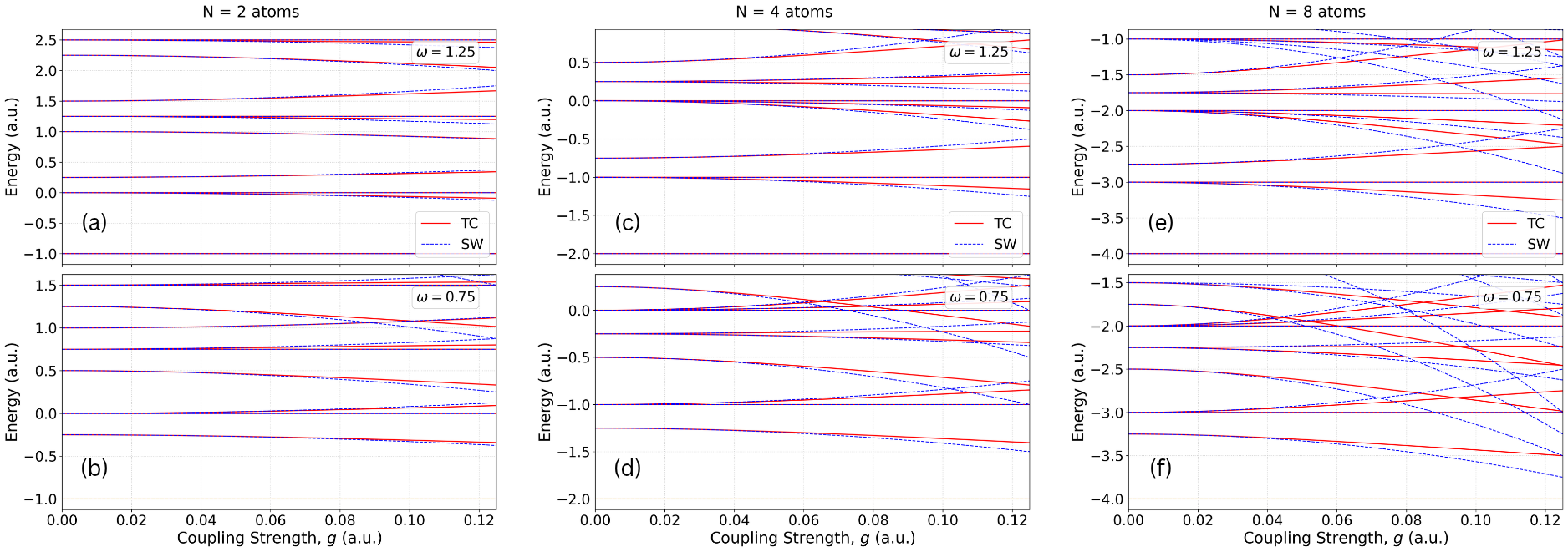}
    \caption{\small 
         Comparison of the energy spectra of the TC Hamiltonian
    (solid red lines) and the SW Hamiltonian (dashed blue lines)
    as a function of the light--matter coupling strength $g$
    for $N=2$ (a,b), $N=4$ (c,d), and $N=8$ (e,f) emitters.
    The cavity frequencies are fixed at $\omega=1.25$
    (top row) and $\omega=0.75$ (bottom row), corresponding
    to negative and positive detunings, respectively.
    The atomic transition frequency is set to $\omega_a=1$ in a.u. The deviations between the TC and the SW energies become more
    pronounced with increasing coupling strength and number
    of emitters.
    }
    \label{fig:gTCSWenergy}
\end{figure*}

\begin{figure}[htbp]
    \centering
\includegraphics[width=\linewidth]{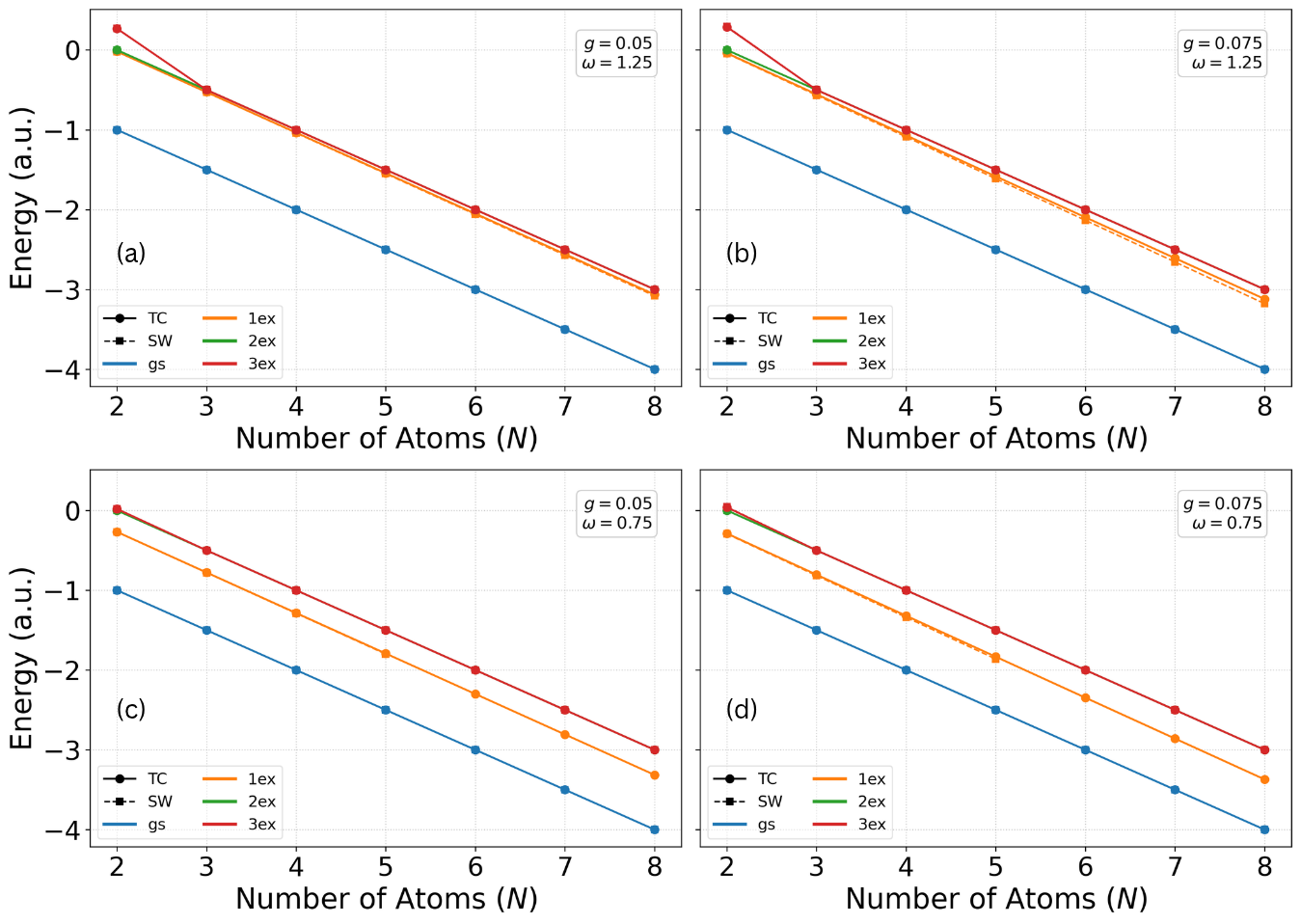}
    \caption{\small 
         Ground-state and three lowest excited-state energies
    of the TC Hamiltonian
    and the SW Hamiltonian
    as a function of the number of emitters $N$.
    The cavity frequencies are $\omega=1.25$ (a,b) and
    $\omega=0.75$ (c,d), with coupling strengths $g=0.05$
    (a,c) and $g=0.075$ (b,d).
    The atomic transition frequency is set to $\omega_a=1$.
    The overlapping energy branches of the second and third
    excited states for $N\geq 3$ originate from the
    degeneracy of the single-excitation dark states.
    }
    \label{fig:EnergyvsN}
\end{figure}
To assess the validity of the effective SW Hamiltonian, we first compare its analytical energy spectrum, given by Eq.~\ref{AnalyticEnergies}, with the numerically exact spectrum of the TC Hamiltonian as a function of the cavity frequency \(\omega\). Throughout our numerical analysis, we set the atomic transition frequency to \(\omega_a=1\) in arbitrary units (a.u.). For the TC model the ten lowest distinct energy eigenvalues are plotted. The photonic Hilbert space is truncated at a maximum photon occupation of \(n_{\max}=4\) ensuring the convergence of our numerical computations. It is important to note that that due to the diagonal-block structure and the Hilbert space dimensionality of the SW Hamiltonian in terms of the photon number $n$, more states need to be plotted in order to capture all the states of the TC model. 

As shown in Fig.~\ref{fig:TCSWenergy}, for the light–matter coupling strength being \(g=0.01\), the analytical SW spectrum and the exact numerical TC spectrum exhibit excellent agreement over most of the investigated frequency range for both \(N=4\) and \(N=8\) emitters as it is shown in Figs.~\ref{fig:TCSWenergy}(a,b) and (e,f). Increasing the coupling strength to \(g=0.075\) in Figs.~\ref{fig:TCSWenergy}(c,d) and (g,h) however, leads to observable deviations between the SW and TC spectra in the vicinity of the light-matter resonance for $\omega=\omega_a=1$. The increasing discrepancy between the two spectra therefore signals the breakdown of the SW effective description in the near-resonant regime.

To further test the accuracy the effective SW Hamiltonian, in Fig.~\ref{fig:gTCSWenergy} we compare the energy spectra as a function of the light–matter coupling strength for fixed detunings. For sufficiently weak coupling $g\leq 0.06$, excellent agreement between the exact and effective spectra is observed for all the considered system sizes and cavity frequencies across all panels in Fig.~\ref{fig:gTCSWenergy}. As the coupling strength increases, the SW solution gradually deviates from the exact TC solution. The deviations become increasingly pronounced in the excited states of the system for increasing number of emitters, going from $N=2$ in Figs.~\ref{fig:gTCSWenergy}(a,b) to $N=4$ in Figs.~\ref{fig:gTCSWenergy}(c,d), to $N=8$ in Figs.~\ref{fig:gTCSWenergy}(e,f), for fixed $\omega$ and $g$.  The validity of the SW description for the excited states is therefore progressively restricted as the number of emitters increases. It is important to highlight however, that for the ground-state there is no deviation between the SW and TC model.

Lastly, in Fig.~\ref{fig:EnergyvsN}, we investigate the dependence of the four lowest energy levels as a function of the number of two-level atoms for different values of the coupling strength $g$ and the cavity frequency $\omega$. The ground-state energy exhibits exact agreement between the SW and the TC models throughout the considered parameter range and decreases linearly with the number of emitters according to \(E_{\mathrm{gs}}=-N\omega_a/2\). This agreement follows from the fact that the zero-excitation state is annihilated by the light–matter interaction Hamiltonian. For the excited states, small deviations between the two models emerge and become more pronounced with increasing coupling strength and system size.  Although Fig.~\ref{fig:EnergyvsN} depicts the four lowest energy eigenstates, not all four energy branches are distinguishable due to degeneracies in the energy spectrum. In particular, for \(N\geq 3\), the second and third excited states become degenerate in both the TC and SW Hamiltonians. This degeneracy originates from the collective symmetry of the light–matter interaction, which gives rise to \(N-1\) degenerate dark states in the single-excitation sector~\cite{JoelReview, TavisCummings}.

\section{Correlations Between Emitters} 

Having compared the numerically exact energy spectrum of the Tavis-Cummings model \cite{TavisCummings} and the energy spectrum obtained from the analytical solution of the SW Hamiltonian \cite{SchriefferWolf}, next we want to look at the photon-mediated correlations between the emitters in the two models. This will allow to examine the accuracy of the SW method for capturing two-body observables.

For this purpose we examine the behavior of the excitation-exchange operator $\sigma^+_i\sigma^-_j$ which destroys an excitation (flips spin down) of the particle $j$ and creates an excitation (flips spin up) in the particle $i$. Since these correlations are encoded in terms the Pauli spin operators, in what follows we will refer to them as spin correlations. In the TC model, the spin correlations depend on the frequency of the photon mode $\omega$ and the light-matter coupling strength $g$ \cite{RaimondHaroche2001, TavisCummings, shore1993}. This is true because in Tavis-Cummings model, the eigenstates of the Hamiltonian have a parametric dependence on $\omega$ and $g$, as it can be seen even the simple case of the Jaynes-Cummings for $N=1$, and the well-known dressed states depend on $\omega$ and $g$~\cite{shore1993, KnightBook2012}. Further, it is important to highlight, that the TC model is invariant under particle exchange and therefore the correlations between two particles are the same for all particle pairs. This property holds also for the SW model. 

The SW Hamiltonian however, bears a crucial property which is not true for the TC model. The eigenstates $|n,J,M\rangle$ of the SW Hamiltonian $H_{\rm SW}$  are independent of $\omega$ and $g$, because as we explained in Section~\ref{Analytic Spectrum} they are eigenstates of the spin operators $\mathbf{S}^2$ and $S_z$ without any reference to the parameters $g$ and $\omega$. Consequently, the expectation value of the spin correlation for any given state $|n,J,M\rangle$ renders a constant value independent of $g$ and $\omega$,
\begin{equation}
    \langle n,J,M| \sigma^+_{i} \sigma^-_{j}|n,J,M\rangle= \text{Constant}.
\end{equation}
The above result means that by integrating out the photonic degrees of freedom, the SW Hamiltonian misses important information about the dependence of the spin correlations with respect to the photon frequency $\omega$ and the light-matter coupling strength $g$.

Since the both models are invariant under particle exchange in what follows we compute the mean (or permutation averaged) spin-correlation operator
\begin{equation}
\overline{\sigma^+\sigma^-}=\frac{1}{N(N-1)} \sum^N_{i \neq j}\sigma^+_i\sigma^-_j=\frac{\left(\mathbf{S}^2 -S^2_z -N\mathbb{I}/2\right)}{N(N-1)}
\end{equation}
Thus, for the expectation value $\langle\overline{\sigma^+\sigma^-}\rangle$ of the mean spin correlations on the eigenstates of $H_{\rm SW}$ we find the analytical expression
\begin{equation}\label{mean_spin}
\langle\overline{\sigma^+\sigma^-}\rangle_{JM}=  \frac{J(J+1)-M^2 -N/2}{N(N-1)} 
\end{equation}
The above formula gives the mean pair-correlations between the two-level emitters in the SW Hamiltoanian.

\subsection{Numerical Simulations of Spin Correlation} 

\begin{figure*}[htbp]
    \centering
\includegraphics[width=\linewidth]{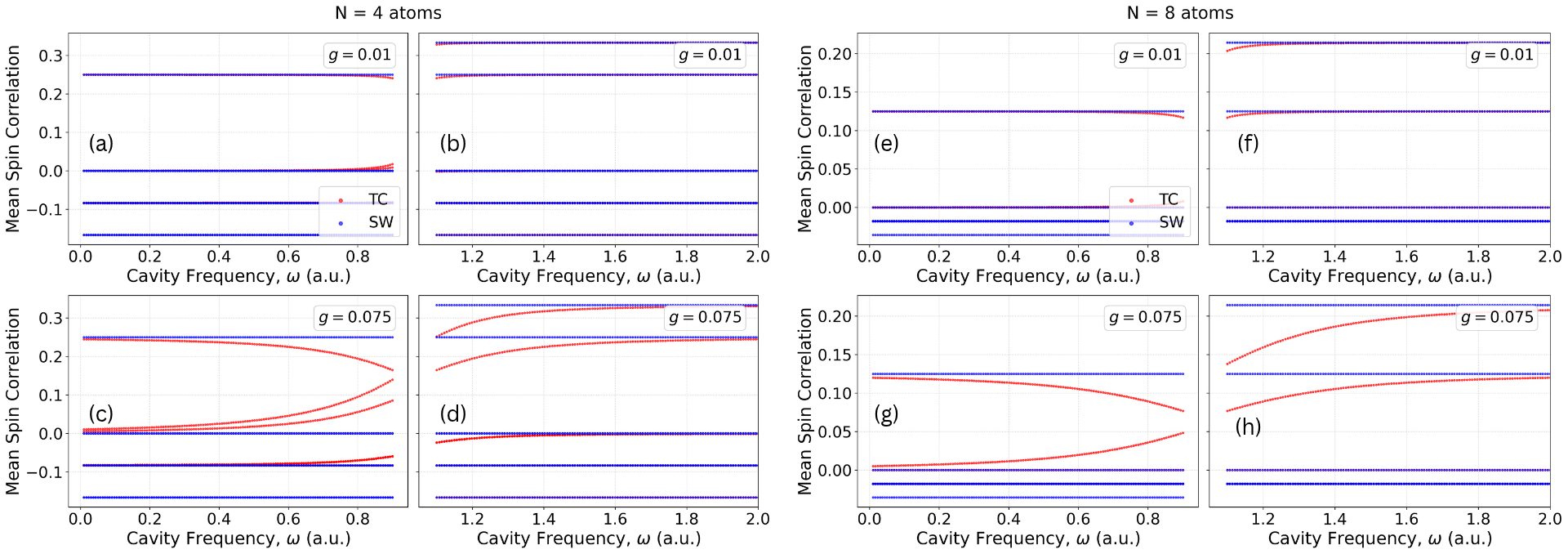}
    \caption{\small 
    Comparison of the mean spin correlations evaluated in
    the eigenstates of the TC Hamiltonian and the
    SW Hamiltonian as a function of the cavity
    frequency $\omega$ for $N=4$ (a--d) and $N=8$ (e--h)
    emitters. The light--matter coupling strengths are
    $g=0.01$ (top row) and $g=0.075$ (bottom row).
    The atomic transition frequency is set to $\omega_a=1$.
    While the SW correlations remain independent of the
    cavity frequency, the TC correlations exhibit a
    pronounced frequency dependence as resonance is approached.
    }
    \label{fig:TCSWcorr}
\end{figure*}

\begin{figure*}[htbp]
    \centering
\includegraphics[width=\linewidth]{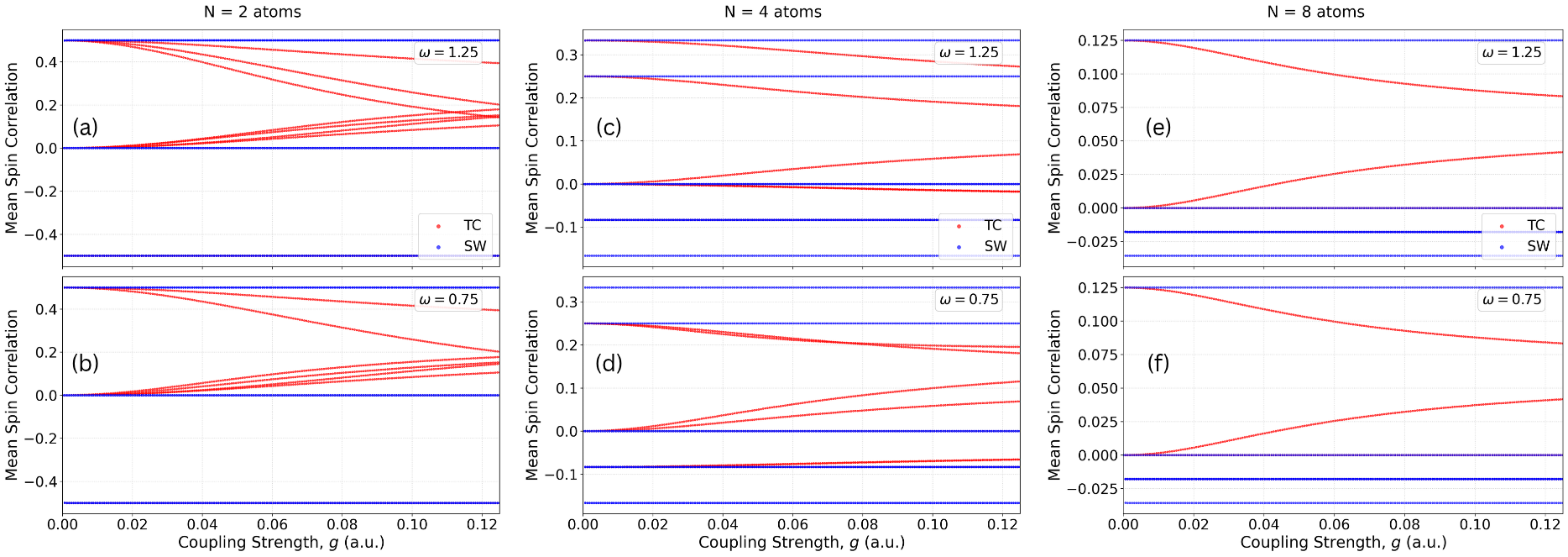}
    \caption{\small 
        Comparison of the mean spin correlations evaluated in
    the eigenstates of the TC Hamiltonian and the
    SW Hamiltonian as a function of the
    light--matter coupling strength $g$ for $N=2$ (a,b),
    $N=4$ (c,d), and $N=8$ (e,f) emitters.
    The cavity frequencies are fixed at $\omega=1.25$
    (top row) and $\omega=0.75$ (bottom row), corresponding
    to negative and positive detunings, respectively.
    The atomic transition frequency is set to $\omega_a=1$.
    In contrast to the constant SW correlations, the TC
    correlations exhibit a dependence on the light--matter
    coupling strength.
    }
    \label{fig:gTCSWcorr}
\end{figure*}

\begin{figure}[htbp]
    \centering
\includegraphics[width=\linewidth]{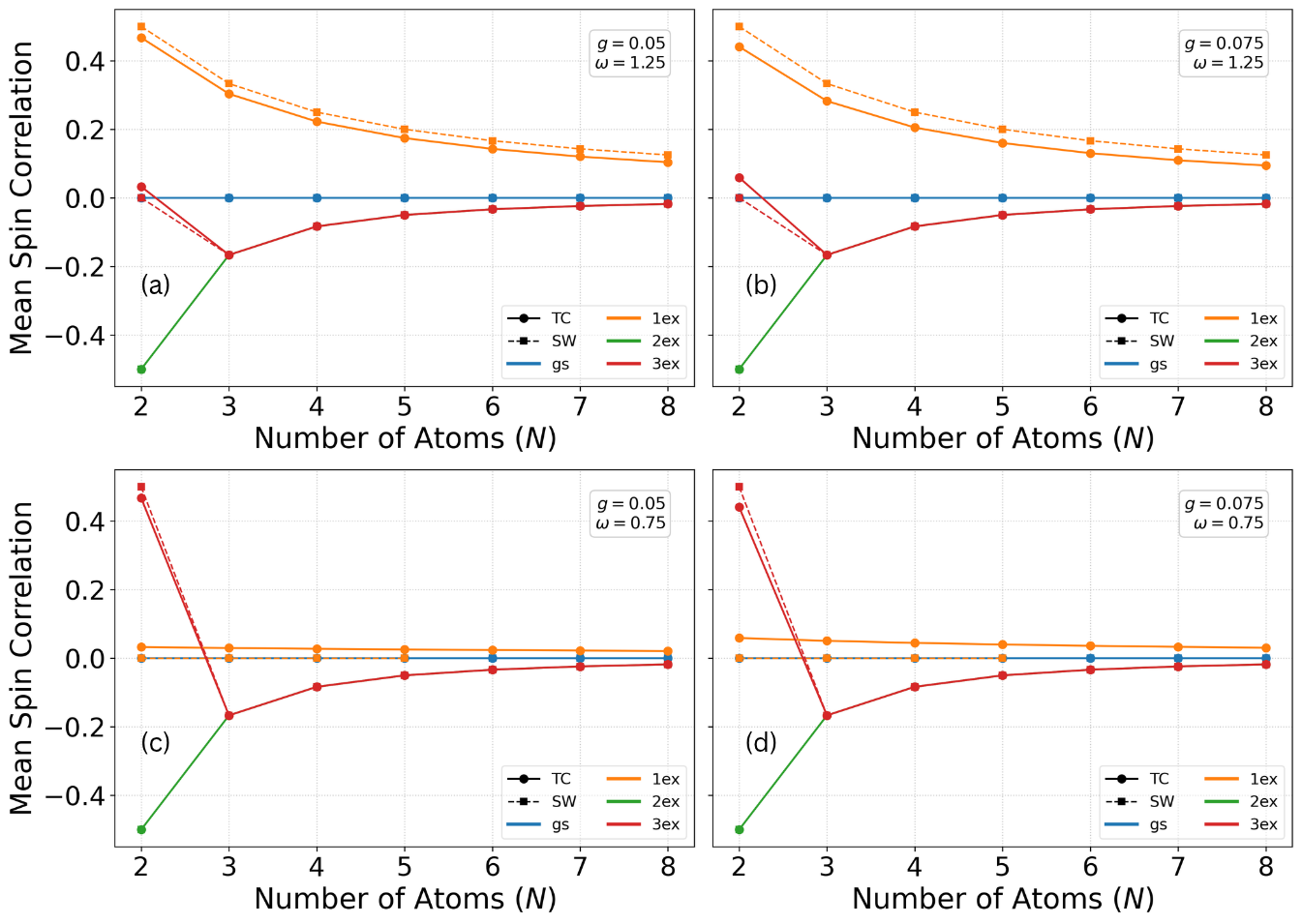}
    \caption{\small 
    Mean spin correlations of the ground state and the three
    lowest excited states of the TC Hamiltonian and the SW Hamiltonian as a function of the number of emitters $N$. The cavity frequencies are
    $\omega=1.25$ (a,b) and $\omega=0.75$ (c,d), with coupling strengths $g=0.05$ (a,c) and $g=0.075$ (b,d).
    The atomic transition frequency is set to $\omega_a=1$.
    The symmetric single-excitation SW state and the
    degenerate single-excitation dark states exhibit
    distinct correlation scaling behaviors of $1/N$ and
    $-1/N^2$, respectively.}
    \label{fig:CorrvsN}
\end{figure}

To investigate the ability of the effective SW Hamiltonian to reproduce the spin correlations of the full TC model, we numerically evaluate the mean spin correlations in the eigenstates of both Hamiltonians. As in the numerical
analysis of the energy spectra, we set the atomic transition frequency to $\omega_a=1$ in a.u. and truncate the photonic Hilbert space at a maximum photon occupation of $n_{\max}=4$ which ensures numerical convergence.

In Fig.~\ref{fig:TCSWcorr}, we present the mean spin correlations as a function of the cavity frequency for \(N=4\) and \(N=8\) emitters at different light–matter coupling strengths. Consistent with the analytical prediction of Eq.~\ref{mean_spin}, the mean spin correlations evaluated in the SW eigenstates remain independent of the cavity frequency. In contrast, the correlations obtained from the exact TC eigenstates exhibit a pronounced dependence on the emitter–photon detuning. For coupling strength $g=0.01$ in Figs.~\ref{fig:TCSWcorr}(a,b,e,f) the agreement betwen the SW and the TC models is quite and deviations only occur when we approach the resonance point for $\omega>0.8$. Deviations between the models become much more pronounced and clearly observable in Figs.~\ref{fig:TCSWcorr}(c,d,g,h) as the coupling strength is increased to $g=0.075$. For this coupling the deviations in the excited-state spin correlations between the SW and the TC model occur for a wider range of frequencies even for $0.5\leq \omega$ where the cavity is detuned from the matter excitation.

We observe a similar result in Fig.~\ref{fig:gTCSWcorr} where the mean spin correlations evaluated in the SW eigenstates remain independent of the coupling strength. The correlations obtained from the exact TC and the effective SW models agree for $g\leq0.02$ but gradually deviate as the coupling strength increases. This phenomenon is observed for all panels in Fig.~\ref{fig:gTCSWcorr} but it increases with the number of coupled emitters as we go from $N=2$ (Fig.~\ref{fig:gTCSWcorr}(a,b)), to $N=4$ (Fig.~\ref{fig:gTCSWcorr}(c,d)) and  to $N=8$ (Fig.~\ref{fig:gTCSWcorr}(e,f)). It is important to note that although the dimension of the Hilbert space increases with the number of emitters, fewer distinct spin-correlation branches are visible in Fig.~\ref{fig:TCSWcorr} and \ref{fig:gTCSWcorr} for larger N. This behavior can be attributed to the increasing degeneracy of the collective-spin states. Multiple linearly independent eigenstates characterized by the same collective-spin quantum numbers yield identical mean spin correlations and consequently overlap in the figure.

In Fig.~\ref{fig:CorrvsN} we investigate the scaling of the mean spin correlations of the four lowest-energy states with respect to the number of emitters. The ground-state correlation vanishes identically in both models throughout the investigated parameter range. For the excited states, we observe distinct scaling behaviors associated with the underlying collective-spin configurations. In particular, for the fully symmetric single-excitation state, characterized by \(J=N/2\) and \(M=1-N/2\), Eq.~\ref{mean_spin} yields a positive mean correlation of \(1/N\). In contrast, the single-excitation dark states, characterized by \(J=N/2-1\), yield a negative correlation of \(-1/[N(N-1)]\). Thus, the positive and negative correlation branches exhibit different asymptotic scaling behaviors, proportional to \(N^{-1}\) and \(-N^{-2}\), respectively. These behaviors are universal and show up for all values of $g$ and $\omega$ shown in Fig.~\ref{fig:CorrvsN}.

Our analytical and numerical results demonstrate that the
mean spin correlations evaluated in the eigenstates of the
effective SW Hamiltonian are independent of the light--matter coupling strength and the cavity frequency. In contrast, the correlations obtained from the full TC
Hamiltonian exhibit a pronounced dependence on these parameters, reflecting the hybridization between the
photonic and collective-spin degrees of freedom. Although the effective SW Hamiltonian accurately reproduces
the energy spectrum in the dispersive regime, the bare spin
correlations evaluated in its eigenstates do not fully capture the correlation structure of the exact TC eigenstates.

\section{Multimode Tavis-Cummings Model}

The SW theory we developed for the single-mode TC model can be generalized for the multimode Tavis-Cummings (mTC) model. The Hamiltonian for the mTC model reads.
\begin{equation}\label{mTC}
    H_{\rm mTC}=\underbrace{\sum^\Lambda_{\mathbf{k}}\omega_{\mathbf{k}} a^{\dagger}_{\mathbf{k}} a_{\mathbf{k}} + \frac{\omega_{a}}{2}\sum^N_i \sigma^z_i}_{H_0} +\underbrace{\sum_{i,{\mathbf{k}}}g_{\mathbf{k}}\left(\sigma^+_ia_{\mathbf{k}} + \sigma^-_ia^{\dagger}_{\mathbf{k}}\right)}_{H_{\rm int}}
\end{equation}
In the above $\omega_{\mathbf{k}}=c|{\mathbf{k}}|$ are the frequencies of the electromagnetic field and ${\mathbf{k}}$ are the wavevectors of the field.  The parameter $\Lambda$ defines the cutoff for the photon wavevector $\mathbf{k}$ in the system. Note that $g_{\mathbf{k}}=d\sqrt{\omega_{\mathbf{k}}/2\epsilon_0 V}$ is the coupling strength of each electromagnetic mode $\omega_{\mathbf{k}}$ and $V$ the quantization volume of the electromagnetic field~\cite{KnightBook2012}. We further highlight that in $H_{\rm mTC}$ we have omitted from $H_{\rm mTC}$ the zero-point energy of multimode field $E_{\rm zpe}(\Lambda)=\sum^{\Lambda}_{\mathbf{k}}\omega_{\mathbf{k}}/2$ for simplicity, as it does not affect the SW transformation.  

The multimode structure enters additively to the Hamiltoanian without any interactions between the photons due to the rotating-wave approximation~\cite{KnightBook2012, shore1993}. Therefore, the SW transformation generalizes straightforwardly to the multimode case and  has the same structure just with a sum over the independent photon modes,
\begin{equation}\label{mSgenerator}
S_{\rm m}=-\sum_{i,{\mathbf{k}}}\frac{g_{\mathbf{k}}}{\omega_a-\omega_{\mathbf{k}}} \left(a^{\dagger}_{\mathbf{k}}\sigma^-_i -a_{\mathbf{k}} \sigma^+_i\right).
\end{equation}
Given the above form for the SW generator and the result in Eq.(\ref{Scommutator}) it is straightforward to confirm that $S_{\rm m}$ satisfies the condition $[S_{\rm m},H_0]=-H_{\rm int}$ for $H_{\rm mTC}$ in Eq.(\ref{mTC}). Then, the multimode extension of the SW Hamiltonian for the mTC model is found to be
\begin{eqnarray}
       &&H_{\rm mSW}=\sum^{\Lambda}_{{\mathbf{k}}}\omega_{\mathbf{k}} a^{\dagger}_{\mathbf{k}} a_{\mathbf{k}} + \frac{\omega_{a}}{2}\sum_i \sigma^z_i +\\
       &+& \sum^{\Lambda}_{{\mathbf{k}}}\frac{g^2_{\mathbf{k}}}{\omega_a-\omega} a^{\dagger}_{\mathbf{k}}a_{\mathbf{k}}\sum_i \sigma^z_i
       + \sum^{\Lambda}_{{\mathbf{k}}}\frac{g^2_{\mathbf{k}}}{\omega_a-\omega_{\mathbf{k}}}\sum_{i,j}\sigma^{+}_i\sigma^-_j.\nonumber
   \end{eqnarray}
The mode occupation operator $a^{\dagger}_{\mathbf{k}}a_{\mathbf{k}}$ commutes $H_{\rm mSW}$ and again we can project $H_{\rm mSW}$ on the eigenstates $|n_{\mathbf{k}}\rangle$ of  $a^{\dagger}_{\mathbf{k}}a_{\mathbf{k}}$ and we have
\begin{eqnarray}
H^{(n_{\mathbf{k}})}_{\rm mSW}=\sum^{\Lambda}_{{\mathbf{k}}}\omega_{\mathbf{k}} n_{{\mathbf{k}}}+\left[\frac{\omega_{a}}{2} +\sum^\Lambda_{{\mathbf{k}}}\frac{n_{\mathbf{k}} g^2_{\mathbf{k}}}{\omega_a-\omega_{\mathbf{k}}}  \right]\sum_i \sigma^z_i\\
+ \left(\sum^{\Lambda}_{{\mathbf{k}}}\frac{g^2_{\mathbf{k}}}{\omega_a-\omega_{\mathbf{k}}} \right)\sum_{i,j}\sigma^{+}_i\sigma^-_j.\nonumber
\end{eqnarray}
Using the property of Pauli matrices  $\sum_i\sigma^+_i\sigma^-_i=(N\mathbb{I}+\sum_i\sigma^z_i)/2$, where $\mathbb{I}$ is the identity, the effective Hamiltonian we can isolate the photon-mediated interaction from the single-partcicle terms,
\begin{eqnarray}\label{mSWeffective}
&&H^{(n_{\mathbf{k}})}_{\rm mSW}=\left[\frac{\omega_{a}}{2} +\sum^{\Lambda}_{\mathbf{k}}\frac{ g^2_{\mathbf{k}}}{\omega_a-\omega_{\mathbf{k}}} \left(n_{\mathbf{k}}+\frac{1}{2}\right) \right]\sum_i \sigma^z_i \nonumber\\
&+& \sum^{\Lambda}_{{\mathbf{k}}}\frac{g^2_{\mathbf{k}}}{\omega_a-\omega_{\mathbf{k}}}\sum_{i\neq j}\sigma^{+}_i\sigma^-_j +\sum^{\Lambda}_{{\mathbf{k}}}\omega_{\mathbf{k}}n_{\mathbf{k}}+\frac{Ng^2_{\mathbf{k}}}{2(\omega_a-\omega_{\mathbf{k}})}\nonumber\\
\end{eqnarray}
In the effective Hamiltonian above the term proportional to $\sigma^z_i$ describes the renormalization of the single-particle spectrum due to the multimode field. In analogy, to the single mode case, we observe both a term which depends on the occupation number of each mode $n_\mathbf{k}$ and a contribution independent of the photon number which is purely vacuum effect. This leads to the following renormalization of the excitation frequency of the emitter
\begin{eqnarray}\label{excitation_correction}
\omega_a\rightarrow \omega_a+\sum^{\Lambda}_{\mathbf{k}}\frac{g^2_{\mathbf{k}}}{\omega_a-\omega_{\mathbf{k}}}.
\end{eqnarray}
The above vacuum correction to the single-particle energy spectrum is a radiative shift due to the interaction of the two-level emitter with the full electromagnetic vacuum, and can be understood as a Lamb shift effect~\cite{Lambshift}. 

Moreover, the all-to-all interactions between the two-level systems appear also in the multimode case and we have a contribution from each photon mode which does not depend on the photon number 
\begin{equation}\label{multimode interactions}
    \mathcal{V}_{\rm m}=\mathcal{V}(\Lambda)\sum_{i\neq j}\sigma^{+}_i\sigma^-_j=\left(\sum^{\Lambda}_{{\mathbf{k}}}\frac{g^2_{\mathbf{k}}}{\omega_a-\omega_{\mathbf{k}}} \right)\sum_{i\neq j}\sigma^{+}_i\sigma^-_j,
\end{equation}
meaning that the mediated interactions are a vacuum-induced phenomenon. Finally, it is important to mention that similarly to the single-mode case, although a constant energy term $\sim Ng^2_{\mathbf{k}}/2(\omega_a\omega_{\mathbf{k}})$ appears in the SW Hamiltonian its ground-state energy does not get modified. This is true because in the ground-state of the SW Hamiltonian all two-level emitter are in their ground state and each emitter yields a negative energy $- g^2_{\mathbf{k}}/2(\omega_a-\omega_{\mathbf{k}})$ and upon summing this over all emitters exactly cancels the positive constant energy term. Therefore the ground-state energy of the SW Hamiltonian is not modified, which is a consequence of the rotating-wave approximation. From the form of the effective Hamiltonian we see that all vacuum induced corrections and interactions terms of the effective Hamiltonian originate from the same kernel $\mathcal{V}(\Lambda)$ defined in Eq.~\ref{multimode interactions}. Thus, the behavior of the multimode effective Hamiltonian condenses to understanding the behavior of $\mathcal{V}(\Lambda)$.

\subsection{Continuum Behavior of Multimode Interaction Strength}

The strength of the photon mediated interactions $\mathcal{V}(\Lambda)$ depends on the sum over the contributions coming from all the photon modes $\omega_{\mathbf{k}}$. After substituting the definition of the light-matter coupling strength $g_{\mathbf{k}}=d\sqrt{\omega_{\mathbf{k}}/\epsilon_0 V}$ we have,
\begin{equation}\label{Mstrength}
    \mathcal{V}(\Lambda)=\frac{d^2}{\epsilon_0 V}\sum^{\Lambda}_{{\mathbf{k}}}\frac{\omega_{\mathbf{k}}}{\omega_a-\omega_{\mathbf{k}}}.
\end{equation}
To understand the behavior of the multimode strength in the continuum we will compute $\mathcal{V}(\Lambda)$ by integrating over all the modes for a one-dimensional (1d), two-dimensional (2d) and the three-dimensional (3d) continuum. In the 3d case the quantization volume is treated as a box $V=L^3$ with length $L$ with periodic boundary conditions which yield spectrum $\omega_{\mathbf{k}}=c|\mathbf{k}|$ with wavevectors  $\mathbf{k}=(k_x,k_y,k_z)=2\pi(n_x,n_y,n_z)/L$ and $n_x,n_y,n_z\in \mathbb{Z}$. Then, we take the continuum limit for by promoting promoting the three-dimensional sum into a three-dimensional integral as $\frac{1}{V}\sum_{\mathbf{k}} \to \frac{1}{(2\pi)^3}\int d^3k$ and we find for the three-dimensional interaction strength,
\begin{eqnarray}
    \mathcal{V}_{3d}(\Lambda)&=& \frac{d^2}{(2\pi)^3\epsilon_0}\int^{\Lambda}_0 \frac{ck d^3k}{\omega_a -ck}=\\
    &=& \mathcal{V}_3\left[\frac{\omega_a^3}{c^3} \ln\!\left( \frac{\omega_a}{\left|\omega_a-c\Lambda\right|} \right) -\frac{\Lambda^3}{3} -\frac{\omega_a \Lambda^2}{2c} -\frac{\omega_a^2 \Lambda}{c^2} \right]\nonumber
\end{eqnarray}\label{eq:VLambda3d}
where $\mathcal{V}_3=d^2/2\pi^2\epsilon_0$. From the above expression we observe that the strength of the photon-mediated interactions in the multimode environment diverges for $\Lambda \to \infty$ with a cubic order $\sim \Lambda^3$. This implies that we have an UV divergent theory, which is a it typical feature of QED~\cite{SchweberQEDHistory, Weinberg, greiner1996}. Most interestingly we observe that the interaction strength diverges also for low-energy photons when their energy matches the excitation energy of the two-level system $\Lambda=\omega_a/c$. This is in agreement with the behavior found in the single-mode TC model and shows the consistency of our approach. At the same time this shows that even if we integrate over the full continuum of modes the divergence in resonance is not removed and highlights the importance of resonant light-matter interaction.

Performing the same procedure for the 1d and the 2d continuum we obtain the results for the interaction strengths respectively,
\begin{eqnarray}
\mathcal V_{1d}(\Lambda) &=& \mathcal V_1 \left[ \frac{\omega_a}{c} \ln\!\left( \frac{\omega_a} {|\omega_a-c\Lambda|} \right) -\Lambda \right],\\
\mathcal V_{2d}(\Lambda) &=& \mathcal V_2 \left[ \frac{\omega_a^2}{c^2} \ln\!\left( \frac{\omega_a} {|\omega_a-c\Lambda|} \right) -\frac{\Lambda^2}{2} -\frac{\omega_a\Lambda}{c} \right],\nonumber
\end{eqnarray}
where $\mathcal V_1 = \frac{d^2}{\pi\epsilon_0 }$ and $\mathcal V_2 = \frac{d^2 }{2\pi\epsilon_0}$ (see more details in Appendix~\ref{continuum strength}). From the above results we observe that also for 1d and 2d the interaction strength diverges for $\Lambda \to \infty$ meaning that the mTC model is divergent in all dimensions. Further, the UV  divergence in 1d is linear $\sim \Lambda$ and in 2d is quadratic $\sim\Lambda^2$ to leading order. Most importantly, we see that logarithmic term appears also in 1d and 2d, and therefore the same low-energy divergence at the resonance point $\Lambda_*=\omega_a/c$ occurs across all dimensions.

\begin{figure}[h]
    \centering
\includegraphics[width=\linewidth]{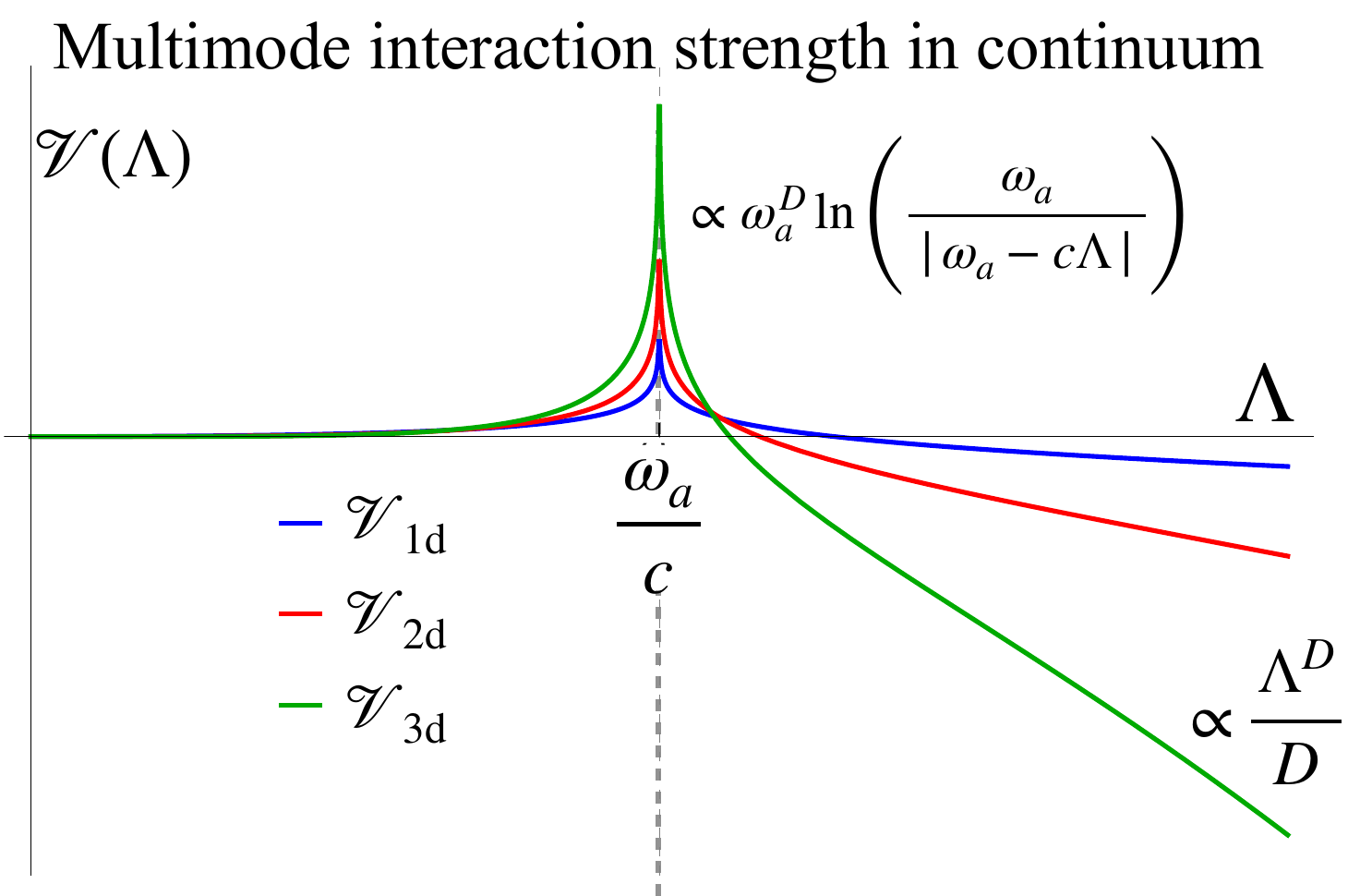}
    \caption{Depiction of the qualitative behavior of the strength of the photon-mediated interactions between the emitters in the free-space continuum $\mathcal{V}(\Lambda)$ as a function of the photonic momentum cutoff $\Lambda$ across one (1d), two (2d) and three (3d) dimensions of space. In low-energies we have a logarithmic singularity at the point of the light-matter resonance while in high-energies we have power-law behavior depending on the dimensionality.}
    \label{interaction_continuum}
\end{figure}

Thus, the analysis in the different dimensions reveals a universal structure. In all dimensions, the effective interaction contains a logarithmic term of the form \begin{equation} \mathcal V_D^{(\log)} \propto \omega_a^{D} \ln\!\left( \frac{\omega_a} {\left|\omega_a-c\Lambda\right|} \right). \label{eq:universalLog} \end{equation} Consequently, the  effective interaction becomes singular when the photonic cutoff encounters the atomic resonance, $\Lambda_*=\omega_a/c$ in all dimensions. This demonstrates that the breakdown of the perturbative Schrieffer-Wolff transformation at resonance is independent of the dimensionality of the photonic environment. Whether one considers a single mode, a one-dimensional waveguide, a two-dimensional continuum, or the full three-dimensional electromagnetic field, integrating out resonant photon modes produces a logarithmic divergence in the effective interaction. At the same time, the coefficient multiplying the logarithm retains information about the dimensionality of the photonic bath. In one, two, and three dimensions, the logarithmic contribution scales as $\omega_a$, $\omega_a^2$, and $\omega_a^3$, respectively. This dimensional dependence therefore provides a direct signature of the underlying photonic continuum. Thus, while the resonant logarithmic divergence is universal, its strength encodes the dimensionality of the electromagnetic environment. In addition, to the low-energy logarithmic divergence, our analysis uncovers that for high-energy photons in the UV limit the interaction strength obeys a power-law with respect to $\Lambda$ for the leading order term,
\begin{equation} \mathcal V_D^{(\rm pow)} \propto \frac{\Lambda^D}{D}. \end{equation}
The above result highlights that also the UV behavior of the model has an underlying structure. The qualitative behavior and most important features of the strength of the multimode interactions in the continuum as a function of the photonic cutoff $\Lambda$ are visualized in Fig.~\ref{interaction_continuum}.

\section{Cavity Suppression of Lamb Shift}

Having analyzed the behavior of the strength multimode radiative effects in the free-space continuum as a function of the photonic cutoff, in what follows we are interested in computing the Lamb shift correction for the multimode TC model inside a cavity by integrating all the electromagnetic modes of the cavity and taking the cutoff $\Lambda$ to infinity. To this end, we will consider a set-up similar to the one of Casimir~\cite{Casimir:1948dh}, namely a cavity which is assumed to be a parallelepiped with perfectly conducting walls of length $L_x = L_y= L$, where $L$ is sufficiently large such that it can be treated in the continuum limit, and cavity mirror distance $L_z=a$. Therefore, the volume of the cavity is $V=aL^2$. The allowed frequencies are given by the well-known formula $\omega_{\mathbf{k}}=c\sqrt{k^2_x+ k^2_y+k^2_z}$ with wavenumbers $k_x=\pi n_x/L, k_y=\pi n_y/L$ and $k_z=\pi n_z/a$, where $n_x,n_y,n_z$ are positive integers. Note that, to every $k_x,k_y,k_z$ correspond two standing waves, unless one of the $n_i$ ($i=x,y,z$) is zero, where there is only one~\cite{Casimir:1948dh, KnightBook2012}. 

From Eq.(\ref{excitation_correction}) the change in the excitation frequency of the emitter due to electromagnetic vacuum is 
\begin{equation}
    \delta \omega_a=\sum^{\Lambda}_{\mathbf{k}}\frac{g^2_{\mathbf{k}}}{\omega_a-\omega_{\mathbf{k}}},
\end{equation}
and for the cavity environment it must be computed by taking the continuum limit for the $(x,y)$ plane while keeping fixed the distance between the cavity mirrors $a$, and summing then contribution from all the modes. What we are most interested here is to compute  for the cavity environment is the difference in $\delta \omega_a$ between the situation where the cavity mirrors are at a finite distance $a$, and the mirror distance being equal to the other two dimensions $a=L$, where $L$ are very large, and can be taken to the continuum limit simulating effectively free-space. Therefore, the difference between the Lamb shift in the cavity and the Lamb shift in the free space is given by
\begin{equation}
    \Delta \Omega_{\rm Lamb}(a)= \delta\omega_{a}(a)- \delta\omega_a(L)
\end{equation}
The above is similar to the process followed by Casimir for computing the vacuum energy in a cavity~\cite{Casimir:1948dh}. Effectively the free-space correction is subtracted from the cavity correction such that it renormalizes the theory providing the finite modification due to the cavity. The contribution from the finite mirror distance $a$ is 
\begin{equation}
   \delta \omega(a)= \frac{2d^2}{\epsilon_0 \pi^2 a} \sum_{n_z=(0)1}^{\infty} \iint^{\infty}_0  \frac{d^2k\sqrt{k^2_x+k^2_y+\frac{\pi^2n^2_z}{a^2}}}{\frac{\omega_a}{c}-\sqrt{k^2_x+k^2_y+\frac{\pi^2n^2_z}{a^2}}}
\end{equation}
while the contribution from the very large distance $L$ which is computed in the 3d continuum is
\begin{equation}
  \delta \omega(L)= \frac{2d^2}{\epsilon_0 \pi^3 }  \iiint^{\infty}_0  \frac{d^3k\sqrt{k^2_x+k^2_y+k^2_z}}{\frac{\omega_a}{c}-\sqrt{k^2_x+k^2_y+k^2_z}}
\end{equation}
Note that in the above expressions we introduced a factor of two in the sums and integrals such that we take into account that there two standing waves for each non-zero wavevector. The fact that for $n_z=0$ there is only one standing wave is indicated in the sum by the notation $n_z=(0)1$ which means that the $n_z=0$ contribution need to be divided by $2$~\cite{Casimir:1948dh, KnightBook2012}. After going to polar coordinates for in-plane momenta $(k_x,k_y) \to (k_r,k_{\theta})$ and integrate over $k_\theta$ which merely introduces a factor $2\pi$  the cavity Lamb shift correction takes the form
\begin{widetext}
    \begin{eqnarray}
    \Delta \Omega_{\rm Lamb}(a)=\frac{4d^2}{\epsilon_0\pi a}\left[\sum^{\infty}_{n_z=(0)1}\int^{\infty}_{0}\frac{k_rdk_r\sqrt{k^2_r+\frac{\pi^2n^2_z}{a^2}}}{\frac{\omega_a}{c}-\sqrt{k^2_r+\frac{\pi^2n^2_z}{a^2}}} - \frac{a}{\pi}\int^{\infty}_0 dk_z \int^{\infty}_0 \frac{k_rdk_r\sqrt{k^2_r+k^2_z}}{\frac{\omega_a}{c}-\sqrt{k^2_r+k^2_z}}\right]
\end{eqnarray}
\end{widetext}
Then, we perform the coordinate transformation $u=a^2k^2_r/\pi^2$, with $du=2a^2 k_r dk_r/\pi^2$, in the $k_r$-dependent integrals and the scaling transformation $w=ak_z/\pi$ and the energy difference takes the form,
\begin{equation}
    \Delta \Omega_{\rm Lamb}(a)=\frac{2\pi d^2}{\epsilon_0 a^3} \left[\sum^{\infty}_{n_z=(0)1}F(n_z)-\int^{\infty}_0 dw F(w)\right]
\end{equation}
 where in the above the function $F$ is given terms of the integral 
\begin{equation}
F(w)=\int^{\infty}_0\frac{du \sqrt{u+w^2}}{\nu_a-\sqrt{u+w^2}}\;\; \textrm{where}\;\; \nu_a=\frac{\omega_a a}{\pi c}.
\end{equation}
The difference between the sum and the integral over the function $F$ can be computed using the Euler-McLaurin summation formula~\cite{Casimir:1948dh, KnightBook2012},
\begin{equation}
    \sum^{\infty}_{n_z=(0)1}F(n_z)-\int^{\infty}_0 dw F(w)=-\frac{F^{\prime}(0)}{12} +\frac{F^{\prime\prime \prime }(0)}{720}+\dots
\end{equation}
and thus we find that $\Delta \Omega_{\rm Lamb}(a)$ up to third-order derivatives of $F$ is
\begin{equation}
     \Delta \Omega_{\rm Lamb}(a)=\frac{2\pi d^2}{\epsilon_0 a^3} \left[-\frac{F^{\prime}(0)}{12} +\frac{F^{\prime\prime \prime }(0)}{720}\right].
\end{equation}
As we show in detail in Appendix~\ref{McLaurin} the first derivative is zero $F^{\prime}(0)=0$ and thus the leading term comes from the third derivative which is $F^{\prime \prime \prime}(0)=-4/\nu_a$. Thus, we find that the leading contribution to the cavity-induced modification in the Lamb shift is
\begin{equation}
    \Delta \Omega_{\rm Lamb}(a)=-\frac{\pi^2 c }{180\epsilon_0}\frac{2 d^2}{\omega_a a^4}.
\end{equation}
From the above result we see that the change in the Lamb shift from the free-space to the cavity environment is negative which implies that the cavity suppresses the Lamb shift effect. This can be intuitively understood from the fact that outside of resonance the cavity has a smaller density of photonic states than free-space. Further, the change is proportional to quadrature of the dipole matrix element of the emitters $d$, and it is inversely proportional to the excitation frequency $\omega_a$ of the emitter. This signifies that low-energy excitations are more susceptible to Lamb shift modification in a cavity environment. Interestingly, the cavity-induced modification of the Lamb shift depends also on the mirror distance $a$ and falls quartically as a function of $a$, $\sim 1/a^4$. This suggests that the Lamb shift can be tuned via changing the distance between the cavity mirrors. This tunability can potentially provide clear signature for experimental observation of the predicted cavity-induced effect. For the mirror distance going to infinity, which means that the cavity is removed, the modification of the Lamb shift goes to zero, and we recover the Lamb shift in free-space. Lastly, we would like to mention that despite the collective coupling of the $N$ emitters to the cavity, no collective effect is observed in the cavity modification of the Lamb shift~\cite{collectiveLambshift}.

\section{Discussion and Outlook}

In this work, we developed a unified Schrieffer-Wolff (SW) description of the Tavis-Cummings model, spanning the conventional single-mode regime and its multimode extension. For the single-mode case, we derived an effective emitter-only Hamiltonian, obtained its exact many-particle spectrum and eigenstates for arbitrary numbers of emitters, and benchmarked its predictions against the exact diagonalization of the Tavis-Cummings model. Our analysis demonstrates that virtual-photon-mediated interactions provide an accurate description of the low-energy physics throughout much of the dispersive regime. However, this description breaks down as resonance is approached, where the effective interaction becomes singular and fails to reproduce the spectral and correlation properties of the full light-matter system. These findings identify the emergence of polaritonic light-matter hybridization as a fundamental limitation of emitter-only effective theories~\cite{ZuecoEffective, GeneralCavityInteractionsFeist, CavitymediatedElectrostatics, PhotonfreeQEDFT} and highlight the entangled nature of the resonant regime.

The multimode extension reveals an even richer structure. By integrating out an entire photonic continuum, we uncovered two complementary signatures of photon-mediated interactions. The first is a dimensionality-dependent UV behavior characterized by a power-law scaling with the photonic cutoff, reflecting the familiar renormalization structure of quantum electrodynamics~\cite{Weinberg, greiner1996}. The second is a universal logarithmic singularity that appears whenever the photonic cutoff encounters the emitter resonance. Remarkably, the existence of this singularity is independent of the dimensionality of the electromagnetic environment, while its strength retains information about the dimensionality of the photonic bath. This establishes a direct connection between effective light-induced interactions, renormalization phenomena, and the spectral structure of the surrounding electromagnetic continuum.

Beyond the effective interaction itself, an important outcome of our multimode SW theory is the prediction of a cavity-induced suppression of the Lamb shift relative to free space~\cite{Lambshift}. Our results demonstrate that this modification is particularly pronounced for low-energy excitations and exhibits a strong dependence on the cavity geometry, decreasing quartically with the mirror separation. This geometric dependence suggests a promising route toward experimentally probing and controlling radiative energy shifts by varying the cavity dimensions. More broadly, our findings highlight the potential of cavity engineering to manipulate quantum electrodynamical effects and motivate future experimental investigations of cavity-modified Lamb shifts~\cite{Lambshift, collectiveLambshift} in quantum emitters.

Several promising directions emerge from this work. On the theoretical side, it would be interesting to develop effective descriptions, potentially going beyond perturbaton theory, capable of capturing the phenomena near the light-matter resonance. Such approaches could clarify how the logarithmic singularities identified here evolve into fully hybridized polaritonic excitations and whether analogous structures survive in the ultrastrong- and deep-strong-coupling regimes~\cite{KonoUltrastrong, UltrastrongReview2019}. It would be also interesting to generalize the present framework to more realistic models of disordered ensembles and multilevel emitters, going beyond the standard Tavis-Cummings approximations. It would also be an exciting development to generalize the SW method to driven-dissipative settings far from equilibrium. The interplay between cavity losses and emitter decoherence may also alter the structure of photon-mediated interactions. On the multimode side, the divergent structures identified here motivate a more detailed renormalization-group~\cite{Weinberg} treatment of cavity QED models and their connection to continuum photonic environments. 

Extending the present framework beyond the rotating-wave approximation, for example to Dicke-type models~\cite{Dicke1954}, and condensed matter models for cavity quantum materials engineering, may provide further insight into the interplay between effective interactions and the emergence of hybrid light-matter degrees of freedom. Going beyond the rotating-wave approximation would be interesting for exploring the behavior of multimode modifications in the ground-state energy and the corresponding macroscopic vacuum forces in cavities interacting with matter~\cite{Casimir:1948dh, ShegaiCasimirForce}. Further, since within the TC model no collective effect is observed in the cavity-induced Lamb shift it might possible that collective Lamb shift~\cite{collectiveLambshift} can emerge beyond the rotating-wave approximation or in non-perturbative treatments. More broadly, the present work opens a route toward a systematic treatment of many-body quantum optical systems and their effective interactions. Such an approach could enable the classification of infrared and ultraviolet structures in cavity-QED models, clarify the role of resonant light-matter hybridization across energy scales, and open new opportunities for controlling collective quantum phenomena through engineered photonic environments.

\begin{acknowledgments}
V.R. acknowledges the financial support provided by the Villanova University Summer Grant program during the summer of 2026. 
\end{acknowledgments}

\appendix

\section{General Schriefer-Wolf Transformation}\label{GeneralSW}

In this appendix we provide the general formulation of the SW transformation for the TC model including higher-order corrections, and all the details in deriving the SW transformation. The SW transformation is defined as a unitary transformation generated by an anti-Hermitian operator \(S\),
\begin{equation}
    H_{\rm SW} = e^{S} H e^{-S}
\end{equation}
Using Campbell's Identity \cite{Campbell1897}, we can rewrite that as,
\begin{eqnarray}
    H_{\rm SW}=e^{S} H e^{-S} = \sum_{n=0}^{\infty} \frac{[S, H]_n}{n!}
\end{eqnarray}
where 
is is a particularly useful formula which is commonly used to conduct unitary transforms in quantum mechanics. By defining the iterated commutator,

$${\displaystyle [S,H]_{n}\equiv \underbrace {[S,\dotsb [S,[S,}_{n{\text{ times }}} H]]\dotsb ],\quad [S,H]_{0}\equiv H,}$$
To eliminate the interaction term \(H_{\rm int}\) to first order, we choose \(S\) such that \(
    [H_0, S] = -H_{\rm int}\).
With this condition satisfied we obtain the following form for the SW Hamiltonian
\begin{align*}
    H_{\rm SW}&= \sum_{n=0}^{\infty} \frac{[S, H]_n}{n!}\\
    &=\sum_{n=0}^{\infty} \frac{[S, H_0]_n}{n!}+\sum_{n=0}^{\infty} \frac{[S, H_{int} ]_n}{n!}\\
    &=H_0-\sum_{n=1}^{\infty} \frac{[S, H_{int} ]_{n-1} }{n!}+\sum_{n=0}^{\infty} \frac{[S, H_{int} ]_n}{n!}\\
    &=H_0+\sum_{n=0}^{\infty}\left(\frac{[S, H_{int} ]_n}{n!}-\frac{[S, H_{int} ]_{n} }{(n+1)!}\right)\\
    &=H_0+\sum_{n=0}^{\infty}[S, H_{int} ]_n \left(\frac{1}{n!}-\frac{1}{(n+1)!}\right)\\
    &=H_0+\sum_{n=0}^{\infty}\frac{n}{(n+1)!}[S, H_{int} ]_n
\end{align*}
As \(\displaystyle \frac{n}{(n+1)!}\) decreases rapidly with increasing $n$, the higher order terms become less important. For $S$ we write the following ansatz
\begin{eqnarray}
    S=g \alpha \sum_j\left(a^{\dagger}\sigma^-_j -a \sigma^+_j\right),
\end{eqnarray}
where the parameter $\alpha$ needs to be found via demanding $[S,H_0]=-H_{\rm int}$. 
Next we compute the commutators of the non-interacting spins and cavity Hamiltonians $H_s$ and $H_p$ respectively  with $S$,
\begin{eqnarray}
  &&  [S,H_s]=g\alpha \omega_a\sum_i \left( a^{\dagger} \sigma^-_i +a \sigma^+_i\right)\\
&& [S,H_p]=-g\alpha \omega\sum_i \left( a^{\dagger} \sigma^-_i +a \sigma^+_i\right)
\end{eqnarray}
To obtain the above results we used the bosonic algebra of the cavity operators and spin algebra of the two-level systems~\cite{GriffithsQM}
\begin{eqnarray}
     &&[a^{\dagger},a^{\dagger}a]=-a^{\dagger} ,\;\; [a,a^{\dagger}a]=a, \;\;\textrm{and}\;\;\nonumber\\ 
     &&[\sigma^z_i,\sigma^{\pm}_j]=\pm 2\sigma^{\pm}_j\delta_{ij}, \;\; [\sigma^+_i,\sigma^-_j]=\sigma^z_i\delta_{ij}.
\end{eqnarray}

We add the results for $[S,H_s]$ and $[S,H_p]$, and we find the result for commutator of the total non-interacting Hamiltonian. 
\begin{equation*}
  [S,H_0]=[S,H_p +H_s]=g\alpha(\omega_a-\omega) \sum_i \left( a^{\dagger} \sigma^-_i +a \sigma^+_i\right)  
\end{equation*}
By demanding $[S,H_0]=-H_{\rm int}$ we find that $\alpha=-1/(\omega_a-\omega)$. Thus, the final expression for the SW transformation is
\begin{equation}
    S=-\frac{g}{\omega_a-\omega} \sum_j\left(a^{\dagger}\sigma^-_j -a \sigma^+_j\right).
\end{equation}
which depends on the detuning between the cavity and the atoms $\Delta=\omega_a-\omega$. Having found the generator $S$ for the SW transformation we can compute the effective SW Hamiltonian to all orders in the light-matter coupling strength $g$.

\subsection{Second Order Correction}
The second order contribution to the SW Hamiltonian is given by the commutator $\frac{1}{2}[S,H_{\rm int}]$. Below we compute the commutator in detail.
\begin{widetext}
    \begin{eqnarray}
 \frac{1}{2} [S,H_{\rm int}]&=&-\frac{g^2}{2(\omega_a-\omega)}\sum_{i,j}[a^{\dagger}\sigma^-_j -a \sigma^+_j, \sigma^+_ia + \sigma^-_ia^{\dagger} ]=-\frac{g^2}{2(\omega_a-\omega)}\sum_{i,j}\left([a^{\dagger}\sigma^-_j,\sigma^+_ia] -[a \sigma^+_j, \sigma^-_ia^{\dagger} ] \right)\nonumber\\
    &=&-\frac{g^2}{2(\omega_a-\omega)} \sum_{i,j}\left(a^{\dagger}[\sigma^-_j,\sigma^+_i]a +\sigma^+_j[a^{\dagger},a]\sigma^-_i\right)- \left(a[\sigma^+_j,\sigma^-_i]a^{\dagger}+ \sigma^-_i[a,a^{\dagger}]\sigma^+_j\right)\\
    &=&-\frac{g^2}{2(\omega_a-\omega)} \sum_i\left(-\sigma^z_ia^{\dagger}a\delta_{ij}-\sigma^+_j\sigma^{-}_i -\sigma^z_iaa^{\dagger}\delta_{ij} -\sigma^-_i\sigma^+_j \right)=\frac{g^2}{\omega_a-\omega}\sum_i \sigma^z_i a^{\dagger}a+\frac{g^2}{\omega_a-\omega}\sum_{i,j}\sigma^{+}_i\sigma^-_j.\nonumber
    \end{eqnarray}
\end{widetext}
The above terms are the ones we described and treated in the main text.

\subsection{Third Order Correction}
The third order correction to the SW Hamiltonian is given by the term $\frac{2}{3!}[S,[S,H_{\rm int}]]$. Below we compute the commutator $[S,[S,H_{\rm int}]]$.
\begin{widetext}
    \begin{eqnarray}
    &&[S,[S,H_{\rm int}]]=-\frac{2g^3}{(\omega_a-\omega)^2}\left[\sum_k\left(a^{\dagger}\sigma^-_k -a \sigma^+_k\right), \sum_i \sigma^z_i a^{\dagger}a+\sum_{i,j}\sigma^{+}_i\sigma^-_j \right]\nonumber\\
    &&=-\frac{2g^3}{(\omega_a-\omega)^2} \left(\sum_{i,k}[a^{\dagger}\sigma^-_k -a \sigma^+_k, \sigma^z_i a^{\dagger}a]+ \sum_{i,j,k}[a^{\dagger}\sigma^-_k -a \sigma^+_k, \sigma^{+}_i\sigma^-_j ]\right)\\
    &&=-\frac{2g^3}{(\omega_a-\omega)^2} \left(\sum_{i} (2 a^\dagger a a^\dagger\sigma ^-_i +2a a ^{\dagger} a\sigma _{i}^{+})  - \sum_{i,j} (a^\dagger \sigma _{j}^-\sigma _{i}^z + a \sigma _{i}^{z}\sigma _{j}^{+}+a^{\dagger} \sigma _{i}^{z}\sigma _{j}^{-}+ a \sigma _{i}^{+}\sigma _{j}^{z})\right)\nonumber
\end{eqnarray}
\end{widetext}
Note that in order to derive the third order correction we used the following intermediate results for the commutators between spins and photons,
\begin{eqnarray}
    &&[a^{\dagger}\sigma^-_k -a \sigma^+_k, \sigma^z_i a^{\dagger}a]=[a^{\dagger}\sigma^-_k, \sigma^z_i a^{\dagger}a]-[a \sigma^+_k, \sigma^z_i a^{\dagger}a]\nonumber\\
&&=2 \sigma ^-_k \delta_{ik}a^\dagger a ^\dagger a - \sigma _{i}^z\sigma _{k}^-a^\dagger+2\sigma _{k}^{+} \delta _{ik}a a ^{\dagger} a-a \sigma _{i}^{z}\sigma _{k}^{+}\nonumber\\
\end{eqnarray}
and

\begin{eqnarray}
  &&  [a^{\dagger}\sigma^-_k -a \sigma^+_k, \sigma^{+}_i\sigma^-_j ]=[a^{\dagger}\sigma^-_k, \sigma^{+}_i\sigma^-_j ]-[a \sigma^+_k, \sigma^{+}_i\sigma^-_j ]\nonumber\\
&&=-a^{\dagger} \sigma _{k}^{z}\delta _{ik}\sigma _{j}^{-}-a \sigma _{i}^{+}\sigma _{k}^{z}\delta _{kj}
\end{eqnarray}

We notice that the third order SW Hamiltonian contains non-linear terms in the photon operators which are not present in the second order SW Hamiltonian. The third order SW Hamiltonian is more accurate than the second order one, but more complicated to work with. Actually, the third order corrections to the SW Hamiltonian in terms of computational complexity are equally complex to the original TC Hamiltonian and therefore the third order corrections do not provide any numerical or analytical advantage. In practice, for corrections going beyond the second order it is best to solve numerically via exact diagonalization the TC model, as we did in the main text, since the SW approach does not provide any further simplifcation.

\section{Computation of Euler-McLaurin formula}\label{McLaurin}

In this Appendix we provide details related to the Euler-McLaurin summation formula~\cite{KnightBook2012, Casimir:1948dh} that was used in the computation of the cavity modification of the Lamb shift $ \Delta \Omega_{\rm Lamb}(a)$, 
\begin{equation}
   \Delta \Omega_{\rm Lamb}(a)=\frac{2\pi d^2}{\epsilon_0 a^3} \left[\sum^{\infty}_{n_z=(0)1}F(n_z)-\int^{\infty}_0 dw F(w)\right]
\end{equation}
 where in the above the function $F$ is given terms of the integral 
\begin{equation}
F(w)=\int^{\infty}_0\frac{du \sqrt{u+w^2}}{\nu_a-\sqrt{u+w^2}}\;\; \textrm{where}\;\; \nu_a=\frac{\omega_a a}{\pi c}.
\end{equation}
The Euler--Maclaurin summation formula,  gives \begin{equation} \sum_{n=1}^{\infty}F(n) - \int_0^\infty F(w)\,dw = -\frac{F(0)}{2} -\frac{F^{\prime}(0)}{12} +\frac{F'''(0)}{720} +\cdots  \label{eq:EM} \end{equation}
In the energy difference $\Delta \Omega_{\rm Lamb}(a)$ the sum goes start from $n_z=0$ with the $0_{\rm th}$ coming with a prefactor of $\frac{1}{2}$ as we explained in main text due to the single standing for the zero modes. Therefore, the term $F(0)$ term cancels from $\delta E_{\rm int}(a)$ and we have that 
\begin{equation}
    \Delta \Omega_{\rm Lamb}(a)=\frac{2\pi d^2}{\epsilon_0 a^3} \left[-\frac{F^{\prime}(0)}{12} +\frac{F^{\prime\prime \prime }(0)}{720}+\dots\right]
\end{equation}

The difference between the sum and the integral over the function $F$ can be computed using the Euler-McLaurin summation formula,
\begin{equation}
    \sum^{\infty}_{n_z=(0)1}F(n_z)-\int^{\infty}_0 dw F(w)=-\frac{F^{\prime}(0)}{12} +\frac{F^{\prime\prime \prime }(0)}{720}+\dots
\end{equation}

In order to isolate the diverging terms in $F(w)$ we introduce a cutoff $\mathcal{U}$ and we have 
\begin{equation}
    F_{\mathcal{U}}(w)=\int_0^\mathcal{U} du\, \frac{\sqrt{u+w^2}} {\nu_a-\sqrt{u+w^2}}
\end{equation}
The integral can be compute by a changing to  variable $t$,
\begin{equation} t=\sqrt{u+w^2}, \qquad du=2t\,dt, \end{equation} and we obtain
\begin{equation} F_{\mathcal{U}}(w) = 2\int_w^{\sqrt{\mathcal{U}+w^2}} dt\, \frac{t^2}{\nu_a-t}. \end{equation} Using \begin{equation} \frac{t^2}{\nu_a-t} = - \left( t+\nu_a+\frac{\nu_a^2}{t-\nu_a} \right), \end{equation} one finds \begin{equation} F_{\mathcal{U}}(w) = - \Big[ t^2 + 2\nu_at + 2\nu_a^2\ln|t-\nu_a| \Big]_{w}^{\sqrt{\mathcal{U}+w^2}}. \end{equation} 
The above expression contains the $\mathcal{U}$-dependent terms which diverge for $\mathcal{U} \to \infty$. However, these terms do not contribute to the derivatives of $F_{\mathcal{U}}$ at $w=0$ which enter the Euler-McLaurin summation formula. 

The first derivative of $F_{\mathcal{U}}$ at $w=0$ we find it to be zero,  $F_{\mathcal{U}}^{\prime}(0)=0$.  The leading finite contribution therefore comes from \(F_{\mathcal{U}}'''(0)\), which we find it to be  
\begin{equation} F_{\mathcal{U}}'''(0) = -\frac{4}{\nu_a}. \end{equation}
From the above results we see indeed that the derivative of the function $F$ are independent of the cutoff $\mathcal{U}$ and therefore we find that the leading in the Euler-McLauring formula for $F$ is
\begin{equation}
    \sum^{\infty}_{n_z=(0)1}F(n_z)-\int^{\infty}_0 dw F(w)= -\frac{4}{720 \nu_a} =-\frac{1}{180} \frac{\pi c}{\omega_a a}
\end{equation}

\section{Multimode interaction strength in one, two and three dimensional continuum} \label{continuum strength}

To elucidate the role of dimensionality, we evaluate the effective interaction $\mathcal{V}(\Lambda)$ generated by integrating out a continuum of photonic modes. The photon dispersion relation is $\omega_{\mathbf{k}} = c |\mathbf{k}|$ and introduce an ultraviolet momentum cutoff $\Lambda$. The effective interaction generated by the SW transformation is \begin{equation} \mathcal{V}(\Lambda) = \frac{d^2}{\epsilon_0} \frac{1}{L^D} \sum_{\mathbf{k}} \frac{\omega_{\mathbf{k}}} {\omega_a-\omega_{\mathbf{k}}}, \label{eq:VDgeneral} \end{equation} where $D$ denotes the dimensionality of the photonic continuum.

\subsubsection{One-dimensional continuum} For a one-dimensional quantization length $L$ with periodic boundary conditions, \begin{equation} k=\frac{2\pi n_x}{L}, \qquad n_x\in\mathbb Z, \end{equation} and the continuum limit is \begin{equation} \frac{1}{L}\sum_k \rightarrow \frac{1}{2\pi}\int dk. \end{equation} Since the integrand depends only on $|k|$, positive and negative wavevectors contribute equally and therefore \begin{equation} \mathcal V_{1d}(\Lambda) = \frac{d^2}{\pi\epsilon_0} \int_0^\Lambda dk\, \frac{c k}{\omega_a-c k}. \end{equation} 
Performing the integration yields \begin{equation}  \mathcal V_{1d}(\Lambda) = \mathcal V_1 \left[ \frac{\omega_a}{c} \ln\!\left( \frac{\omega_a} {|\omega_a-c\Lambda|} \right) -\Lambda \right]\;\; \textrm{with}\;\; \mathcal V_1 = \frac{d^2}{\pi\epsilon_0 }.  \label{eq:VLambda1d} \end{equation}
We observe that the ultraviolet behavior is linearly divergent, $\mathcal V_{1d}(\Lambda\rightarrow \infty) \sim -\mathcal V_1 c\Lambda$, while a logarithmic divergence appears at the resonant scale $c\Lambda_*=\omega_a$. Importantly, the coefficient of the logarithm is proportional to $\omega_a$. 

\subsubsection{Two-dimensional continuum} 

For a square quantization area $A=L^2$, the allowed wavevectors are \begin{equation} \mathbf{k} = (k_x,k_y) = \frac{2\pi}{L} (n_x,n_y), \end{equation} and the continuum limit becomes \begin{equation} \frac{1}{A}\sum_{\mathbf{k}} \rightarrow \frac{1}{(2\pi)^2} \int d^2k . \end{equation} Using polar coordinates, $d^2k=2\pi k\,dk$, we obtain \begin{equation} \mathcal V_{2d}(\Lambda) = \frac{d^2}{2\pi\epsilon_0} \int_{0}^{\Lambda} dk\, \frac{c k^{2}} {\omega_a-c k}. \end{equation} The resulting interaction strength is \begin{equation} \mathcal V_{2d}(\Lambda) = \mathcal V_2 \left[ \frac{\omega_a^2}{c^2} \ln\!\left( \frac{\omega_a} {|\omega_a-c\Lambda|} \right) -\frac{\Lambda^2}{2} -\frac{\omega_a\Lambda}{c} \right]  \label{eq:VLambda2d} \end{equation} with \begin{equation} \mathcal V_2 = \frac{d^2 }{2\pi\epsilon_0}. \end{equation} The ultraviolet divergence is now quadratic, \begin{equation} \mathcal V_{2d}(\Lambda\rightarrow\infty) \sim -\mathcal V_2 \frac{\Lambda^2}{2}, \end{equation} while the logarithmic resonance remains located at $c\Lambda_*=\omega_a$.  In contrast to the one-dimensional case, the coefficient of the logarithm scales as $\omega_a^2$.

\bibliographystyle{unsrt}
\bibliography{references}

\end{document}